%% file: main.tex
\documentclass{article}

\usepackage{arxiv}

\usepackage[utf8]{inputenc} %
\usepackage[T1]{fontenc}    %
\usepackage[hidelinks]{hyperref}       %
\usepackage{url}            %
\usepackage{booktabs}       %
\usepackage{amsfonts}       %
\usepackage{amssymb}
\usepackage{amsmath}
\usepackage{nicefrac}       %
\usepackage{microtype}      %
\usepackage{graphicx}
\usepackage{xcolor}
\usepackage[authoryear,round]{natbib}
\usepackage{doi}
\usepackage{tikz}
\usepackage{placeins} %
\usetikzlibrary{arrows.meta, shapes.geometric, positioning, fit, calc}

\tikzstyle{start} = [circle, draw, minimum size=2.8cm, align=center, fill=black!10]
\tikzstyle{output} = [circle, draw, minimum size=2.8cm, align=center, fill=black!10]
\tikzstyle{decision} = [diamond, draw, minimum width=2cm, minimum height=2cm, align=center, fill=orange!30]
\tikzstyle{process} = [rectangle, draw, minimum width=3.5cm, minimum height=1cm, align=center, fill=orange!30]
\tikzstyle{model} = [rectangle, draw, minimum width=5cm, minimum height=4cm, align=center, fill=orange!10]

\tikzstyle{arrow} = [-{Stealth[length=3mm]}]

\title{Wave propagation through consolidated and broken sea ice: consequences for wave-induced breakup and apparent attenuation}

\author{Noah S.~Day\thanks{Corresponding author: \texttt{noah.day@unimelb.edu.au}} \\
	School of Mathematics and Statistics\\
	University of Melbourne\\
	Parkville VIC 3010, Australia \\
	\And
	Luke G.~Bennetts \\
	School of Mathematics and Statistics\\
	University of Melbourne\\
	Parkville VIC 3010, Australia \\
	\And
	Siobhan P.~O'Farrell \\
	School of Mathematics and Statistics\\
	University of Melbourne\\
	Parkville VIC 3010, Australia \\
}

\renewcommand{\shorttitle}{Wave propagation through consolidated and broken sea ice}

\hypersetup{
pdftitle={Wave attenuation and transmission in broken and consolidated sea ice shape wave-induced breakup and apparent attenuation},
pdfauthor={Noah S. Day, Luke G. Bennetts, Siobhan P. O'Farrell},
pdfkeywords={sea ice, ocean waves, wave attenuation, marginal ice zone, wave-induced breakup},
}

\begin{document}
\maketitle

\begin{abstract}
    Surface waves break up initially consolidated sea ice covers, and, in turn, the broken ice changes how waves propagate. Laboratory experiments and theory indicate that a consolidated ice cover reflects more and transmits less of an incident wave at its edge than a broken ice cover, whilst a broken ice cover causes stronger attenuation of the transmitted waves over distance travelled. Here, the one-dimensional wave--ice interaction model of \citet{williamsOceanModelling2013a,williamsOceanModelling2013b} is modified to incorporate changes in wave propagation as the ice cover transitions from being consolidated to broken. Consolidated and broken ice covers are modelled with damped elastic plate and mass loading theories, respectively, which set (i)~the attenuation coefficient and (ii)~the ice-edge reflection and transmission. The modified model is used to study the extent of wave-induced breakup of an initially consolidated ice cover. It is shown that including the transition in wave propagation characteristics as the ice breaks up can reduce the distance over which waves break the ice by several tens of kilometres. Further, a synthetic test shows that attributing the ice-edge reflection and transmission loss to attenuation results in attenuation being overestimated by factors that can be over  two orders of magnitude. The findings have implications for the interpretation of wave attenuation from field measurements, and highlight the need for concurrent observations of waves and the state of the ice cover.
\end{abstract}


\paragraph{Highlights}
\begin{itemize}
\item Wave--ice interaction model links ice breakup to changes in edge transmission and attenuation
\item Including breakup-driven changes can shrink the breakup zone by tens of kilometres
\item Treating ice-edge losses as attenuation can overestimate it by more than 150-fold
\end{itemize}

\newpage %
\section{Introduction} \label{sec:intro}

Sea ice in both polar regions are in states of decline~\citep{stroeveEnviron.Res.Lett.2018, purichCommunEarthEnviron2023}.
Their reductions are thought to contribute to a positive feedback mechanism in which less sea ice gives ocean surface waves a longer fetch over which to grow~\citep{thomson2014swell}, and the larger waves then break up more of the remaining sea ice pack, leaving it susceptible to further retreat~\citep{bennetts2010three}.
Indirect evidence of this feedback has been observed in the Southern Ocean, where the advance (retreat) of sea ice correlates with decreasing (increasing) wave heights~\citep{kohoutNature2014}.
Such trends and hypotheses have intensified research into ocean wave--sea ice interactions~\citep{bennettsPhil.Trans.R.Soc.A.2022, squirePhil.Trans.R.Soc.A.2022a}, driving efforts to incorporate wave--ice interaction processes into standalone sea ice models~\citep{bennettsTheCryosphere2017, boutinJ.Geophys.Res.Oceans2018, roachJ.Geophys.Res.Oceans2018, batesonTheCryosphere2020} and coupled ocean wave--sea ice models~\citep{roachJ.Adv.Model.EarthSyst.2019, boutinTheCryosphere2020}.
Nonetheless, the predictive skill of wave models in ice-covered seas remains limited~\mbox{\citep{hermanFront.Mar.Sci.2024}}, with key challenges arising because the properties of the ice cover affect ocean wave propagation characteristics~\mbox{\citep{shenPhil.Trans.R.Soc.A.2022}}, but with very few concurrent observations of both sea ice and waves available~\citep{alberelloNatCommun2022}.

Most existing studies focus on coupling sea ice and ocean waves through (i)~sea ice attenuating wave energy over distance travelled~\citep{robinPhil.Trans.R.Soc.Lond.A1963, squireNature1980, wadhamsJ.Geophys.Res.1988}, and (ii)~waves breaking up larger floes~\citep{kohout2016situ}.
Wave attenuation due to sea ice is attributed to wave scattering when wavelengths are comparable to floe sizes~\citep{meylanOceanModelling2021} and dissipation when wavelengths are much longer than floe sizes~\citep{ardhuinGeophysicalResearchLetters2020}.
The dominant source(s) of dissipation are debated \citep{bennetts2025waves} and theoretical models for wave attenuation due to dissipation are usually tuned to observational data~\citep{mosigJGROceans2015}.
Wave attenuation in the sea ice pack typically follows exponential decay~\citep{robinPhil.Trans.R.Soc.Lond.A1963, squireNature1980, wadhamsJ.Geophys.Res.1988}, such that, for a spectral density function, $S(\omega)$, the rate of change over distance is given by $\mathrm{d}S(\omega)/\mathrm{d}x = -\alpha(\omega) S(\omega)$, where  $\alpha(\omega)$ is known as the attenuation coefficient and $\omega$ is angular frequency.
For a given incoming wave spectrum,
the attenuation coefficient determines the point in the sea ice cover at which breakup can no longer occur~\citep{kohoutJ.Geophys.Res.2008}, thereby establishing a close relationship between attenuation and ice breakup.
The attenuation coefficient typically increases with angular frequency according to a power-law relation, which provides a means to assess whether a given theory for wave energy dissipation is viable~\citep{meylanJ.Geophys.Res.Oceans2018}.

Both models~\citep{montielJ.FluidMech.2016, boutinJ.Geophys.Res.Oceans2018, meylanOceanModelling2021} and observations~\citep{stopaProc.Natl.Acad.Sci.U.S.A.2018a, rogersColdRegionsScienceandTechnology2021, montielJ.Phys.Oceanogr.2022} indicate that wave attenuation depends on the properties of the ice pack, including concentration, thickness, and floe size.
\mbox{\cite{collinsGeophys.Res.Lett.2015}} observed wave activity from a ship within the ice pack, as the ice cover transitioned from being consolidated (unbroken/large floes) to a broken state (small floes), and identified a phase of strong attenuation as the waves broke up the ice cover.
In situ buoy observations by \mbox{\cite{ardhuinGeophysicalResearchLetters2020}} showed weaker attenuation among broken floes than in the consolidated ice, and those of \mbox{\cite{hosekovaJGROceans2020}} for pancake and frazil ice showed attenuation about three times higher within 500\,m of the ice edge than farther into the ice pack, from estimates referenced to the incident open-water spectrum.

\citet{passerottiJ.Phys.Oceanogr.2022} analysed a laboratory wave tank experiment on wave-induced model ice breakup and observed transitions in wave propagation as the ice cover evolved from a consolidated (continuous, unbroken) sheet to a collection of broken floes~\citep[also see related wave flume experiments by][]{dolatshahPhysicsofFluids2018}.
For consolidated ice, the first measurement location in the ice-covered region showed a sharp drop in the wave height relative to the incident wave field.
In contrast, where the ice at the edge was broken, the wave height dropped little at the first location, but it was attenuated more strongly thereafter.
The wave height drop for consolidated ice is attributed primarily to wave reflection by the consolidated ice edge, so that only a proportion of the incident wave field is transmitted into the ice-covered region.

The findings from the laboratory experiments somewhat resemble the observation of \mbox{\cite{collinsGeophys.Res.Lett.2015}} that waves switch from almost zero transmission to total transmission as the ice cover breaks up.
However, observations of waves in the ice pack are usually interpreted only in terms of wave attenuation, so that the derived attenuation coefficients combine the effects of transmission and attenuation, which is associated with the concept known as ``apparent attenuation''~\citep{hermanFront.Mar.Sci.2024}.
Based on such observations, \citet{kousalJGROceans2022} coupled wave-induced breakup to a binary switch in the WAVEWATCH~III spectral wave model~\citep{ww3dg2019}, in which broken ice attenuates waves 10 to 100 times less than unbroken ice.

Motivated by the findings of \citet{passerottiJ.Phys.Oceanogr.2022}, \cite{pittProc.R.Soc.A.2024} developed a theoretical model of wave propagation through ice covered waters, based on the classical description of the ice floes as floating thin elastic plates with dissipation due to drag pressure proportional to the particle velocity at the wave--ice interface \citep[``Robinson--Palmer'' damping;][]{squireAdv.IceTechnol.Proc3rdIntConfIceTechnol.EdsTKMurthyWMSackingerPWadhams1992}.
They studied ice covers with different degrees of breakup (quantified in terms of mean floe size relative to the incident wavelengths), ranging from consolidated ice covers (large floes) to  broken ice covers (small floes).
For consolidated ice covers, they found far below total transmission of the incident wave to the ice cover, compared with almost total transmission for broken ice covers.
They also found significant differences between consolidated and broken ice covers in terms of the attenuation of the waves over distance through the ice-covered region, with attenuation greater for broken ice than consolidated ice.
However, ice breakup in their model was prescribed, i.e., it was not implemented dynamically in response to wave forcing.

\citet{dumontJ.Geophys.Res.2011} first coupled wave propagation to wave-induced breakup, in what has become known as a wave--ice interaction model (WIM).
\citet{williamsOceanModelling2013a} developed the ice floe breakup criterion in the WIM, based on wave-induced flexural strain integrated over the wave spectrum, and used it to investigate the distances over which an incident wave field breaks up an initially consolidated ice cover~\citep{williamsOceanModelling2013b}.
The WIM has also been the basis for integrating wave-induced breakup, and, hence, the dependence of lateral melt on floe size~\citep{steeleJ.Geophys.Res.Oceans1992}, in sea ice models through a floe size distribution~\citep{bennettsTheCryosphere2017, williamsTheCryosphere2017, batesonTheCryosphere2020, boutinTheCryosphere2021}, and to simulate the Antarctic marginal ice zone (MIZ), the outer part of the ice cover where waves have broken the ice into small floes~\citep{dayJGROceans2024,bennettsReviewsofGeophysics2024}.
In models that include wave-induced breakup, the attenuation coefficient is typically prescribed independently of floe size~\citep[via dissipation;][]{bennettsTheCryosphere2017, dayJGROceans2024} or derived from a scattering model, so that attenuation responds to breakup~\citep{dumontJ.Geophys.Res.2011, williamsOceanModelling2013a, williamsTheCryosphere2017, roachJ.Adv.Model.EarthSyst.2019, batesonTheCryosphere2020}.
However, to date the WIM has not included the transmission and reflection of waves at the edge of a consolidated ice cover in its wave propagation scheme.
Consequently, it remains unclear how the changes to wave transmission and attenuation resulting from breakup of a sea ice cover  affect the extent of wave-induced breakup, as well as the apparent attenuation inferred from observations.

In this study, we propose a modified version of the WIM~\citep{williamsOceanModelling2013a, williamsOceanModelling2013b} that includes (i)~dependence of wave attenuation on whether the ice cover is consolidated or broken, and (ii)~wave reflection and transmission at the edge of the consolidated ice cover.
Following \citet{pittProc.R.Soc.A.2024} and many studies before theirs~\citep[e.g.,][]{squireAdv.IceTechnol.Proc3rdIntConfIceTechnol.EdsTKMurthyWMSackingerPWadhams1992, williamsOceanModelling2013a}, we adopt the Robinson--Palmer dissipation model, and combine it with the mass-loaded and elastic-plate dispersion relations to represent the broken and consolidated sea ice regimes, respectively~\citep{pitt2025model}.
Wave transmission and reflection are considered to occur at transitions from open water to broken or consolidated ice, or between regions of broken and consolidated ice.
We use the modified WIM to investigate how changes in ice properties between broken and consolidated ice covers affect the extent of wave-induced breakup (a proxy for the MIZ width) and the apparent attenuation.
We examine the coupled evolution of wave propagation and floe sizes to address three questions:
(i)~how do the different attenuation and transmission of broken and consolidated ice change where wave energy is lost along a transect;
(ii)~how does this change the width of the MIZ produced by wave-induced breakup, and its dependence on wave period and ice thickness; and
(iii)~how does the loss at the ice edge affect apparent attenuation rates estimated from the decay of the waves?

\section{Methods}

\subsection{Preliminaries}\label{sec:prelim}

\begin{figure}[!htb]
    \centering
    \input{figures/schematic-3panel}
    \caption{Schematics of wave propagation through sea ice across the three cases considered: (a)~open water to a consolidated ice cover (large floe sizes); (b)~open water to broken ice cover (small floe sizes); and (c)~a broken cover to consolidated cover. At each interface, reflection and transmission occur, denoted by $\mathcal{R}$ and $\mathcal{T}$, respectively.}
    \label{fig:schematic}
\end{figure}
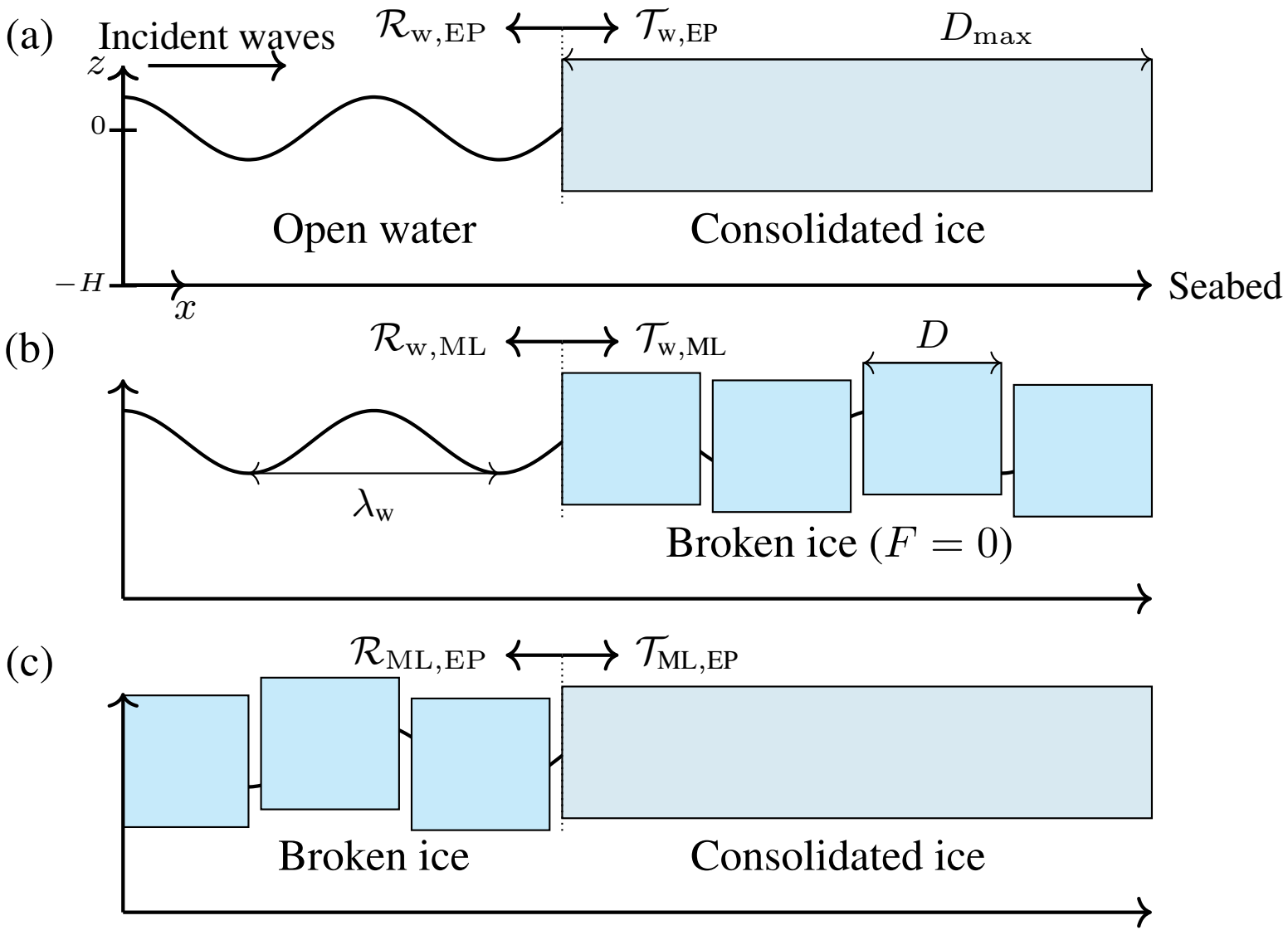

We consider ocean-surface-wave propagation across transitions between three distinct regions, as illustrated in Fig.~\ref{fig:schematic}: open (ice-free) water to consolidated (unbroken) sea ice cover; open water to a broken sea ice cover; and broken ice to consolidated ice.
Let $x$ and $z$ denote the horizontal and vertical coordinates, respectively, with $z=0$ corresponding to the undisturbed open-water free surface and $H$ the depth of the ocean (approximately deep water; see Appendix~\ref{app:dispersion_relation}).

When waves transition from open water to consolidated ice cover (panel a), the sea ice flexes elastically, giving rise to wavelengths that are generally longer than the open-water counterpart ($\lambda_\mathrm{i} > \lambda_\mathrm{w}$).
This wavelength change introduces an impedance mismatch at the interface between open water and ice cover, so that the reflected and transmitted wave amplitudes are determined by the reflection and transmission coefficients, respectively, denoted by $\mathcal{R}$ and $\mathcal{T}$.
At the interface, a fraction $|\mathcal{R}|^2$ of the incident wave energy is reflected, so the transmitted wave carries less energy than the incident wave; we call this fraction the \textit{transmission loss}.
The surface-elevation amplitude also changes across the interface, by the factor $|\mathcal{T}|$, which we call the \textit{amplitude transmission coefficient}; it is the quantity behind the amplitude drop at the ice edge of \citet{pittProc.R.Soc.A.2024}, and it differs from the transmission loss because the energy flux carried per unit squared elevation differs between the two media (\S\ref{sec:transmission}).

The consolidated ice cover is modelled as a thin elastic plate (EP), for which the (deep-water) dispersion relation is~\citep{vaughanProc.R.Soc.A.2009}
\begin{equation} \label{eq:dispersion-relation}
   \left( \frac{F k_\mathrm{i}^4}{\rho_\mathrm{w} g} - \frac{\rho_\mathrm{i} h_\mathrm{i}\omega^2}{\rho_\mathrm{w} g} - \frac{i \Gamma \omega}{\rho_\mathrm{w} g} + 1\right) k_\mathrm{i} = \frac{\omega^2}{g}.
\end{equation}
Here, $h_\mathrm{i}$ is ice thickness, $g$ is gravitational acceleration, and $\rho_\mathrm{i}$ and $\rho_\mathrm{w}$ are
the densities of sea ice and water, respectively.
The first three terms in parentheses on the left-hand side of Eq.~\eqref{eq:dispersion-relation}  represent the elastic, inertial and damping contributions of the sea ice.
The flexural rigidity, $F$, of the EP is
\begin{equation*}%
    F = \frac{Y h_\mathrm{i}^3}{12(1-\nu^2)},
\end{equation*}
where $Y$ is the effective Young's modulus and $\nu$ is the Poisson ratio.
The damping parameter, $\Gamma$ (with units Pa\,s\,m$^{-1}$), applies a drag pressure proportional to the vertical velocity of the plate (the Robinson--Palmer damping model), which gives an attenuation coefficient that obeys a power-law comparable to observations \citep{meylanJ.Geophys.Res.Oceans2018}.
The open-water dispersion relation is found by making the ocean ice-free, i.e., setting $\Gamma=h_\mathrm{i}=0$, to give
\begin{equation} \label{eq:dispersion-open-water}
   k_\mathrm{w} = \frac{\omega^2}{g}.
\end{equation}
The parameter values used throughout are listed in Table~\ref{tab:parameters}.

In broken ice, floes much smaller than the wavelength do not bend \citep{meylanJ.Geophys.Res.1994}, and the ice cover is modelled as a mass-loaded (ML) continuum~\citep{weitzCommPureApplMath1950}.
Its dispersion relation follows from setting the flexural rigidity to zero ($F=0$) in Eq.~\eqref{eq:dispersion-relation}, leaving only the ice mass per unit area~\citep{Wadhams1986} and the damping $\Gamma$~\citep{pitt2025model}.
Waves are also reflected at an open-water--ML interface, but typically much less than at an open-water--EP interface, owing to the smaller wavenumber contrast across the boundary.
By contrast, transitions from the ML to the EP regime can produce substantial transmission losses (Fig.~\ref{fig:schematic}c), as discussed in \S\ref{sec:transmission}.

The regime of each spectral component is set by comparing the mean floe diameter, $\bar{D}$ (\S\ref{sec:breakup}), with the open-water wavelength, $\lambda_\mathrm{w}$:
the ice behaves as a mass-loaded continuum if $\bar{D} < \lambda_\mathrm{w}$ and as an elastic plate if $\bar{D} \geq \lambda_\mathrm{w}$.
We idealise the transition as a step at $\bar{D} = \lambda_\mathrm{w}$, applied separately at each frequency.
An intermediate regime, in which floes are comparable in size to the wavelength, would involve partial flexure and wave scattering by individual floes, which lie outside the scope of this study.
The open-water wavelength is used because it is known a priori, whilst the ice wavelength, $\lambda_\mathrm{i}$, differs between the two regimes, so a criterion based on it would be circular.

\subsection{Wavenumbers and attenuation in each regime} \label{sec:sol_disp_rel}

For each angular frequency, $\omega$, the wavenumbers in open water, $k_\mathrm{w}$, broken (mass-loaded) ice, $k_\mathrm{i}=k_\mathrm{ML}$, and consolidated (elastic plate) ice, $k_\mathrm{i}=k_\mathrm{EP}$, are the roots of the dispersion relation~\eqref{eq:dispersion-relation} for open water ($\Gamma = h_\mathrm{i} = 0$), the mass-loaded regime ($F = 0$) and the elastic plate, respectively (see Appendix~\ref{app:dispersion_relation}).
The attenuation rate of wave energy is $\alpha = 2\,\mathrm{Im}(k_\mathrm{i})$, so that wave energy decays as $e^{-\alpha x}$.

The strength of Robinson--Palmer dissipation is controlled by the damping parameter $\Gamma$.
Values fitted to field observations range from 6.9\,Pa\,s\,m$^{-1}$ for a viscoelastic plate without scattering~\citep{mosigJGROceans2015} to 13 and 13.5\,Pa\,s\,m$^{-1}$ in models with scattering~\citep{williamsOceanModelling2013a, massomNature2018}, and larger values (20--400\,Pa\,s\,m$^{-1}$) have been used in modelling studies~\citep{squireAdv.IceTechnol.Proc3rdIntConfIceTechnol.EdsTKMurthyWMSackingerPWadhams1992, vaughanProc.R.Soc.A.2009, mokusTheCryosphere2022, tavakoliTheCryosphere2023}.
Following \citet{mosigJGROceans2015}, we fit $\Gamma$ to the empirical attenuation of \citet{meylanGeophys.Res.Lett.2014} over periods of 6--23\,s, measured in broken ice at concentrations of about 20--60\,\%, so that the fitted values are effective values for a full ice cover.
Fitting each regime separately (see Appendix~\ref{app:damping_fit}, which also fits wave height along a transect, Fig.~\ref{fig:equivalent_damping}c) gives $\Gamma = 5$\,Pa\,s\,m$^{-1}$ for ML and $13$\,Pa\,s\,m$^{-1}$ for EP.
Because the observations of \cite{meylanGeophys.Res.Lett.2014} were made mostly among floes of diameter 2--20\,m (which are less than the majority of the open water wavelengths considered), we use the ML fitted value ($\Gamma = 5$\,Pa\,s\,m$^{-1}$) in both regimes unless stated otherwise, so that the regimes differ only through their dispersion relations.

\begin{figure}[!htb]
    \centering
    \includegraphics[width=\linewidth]{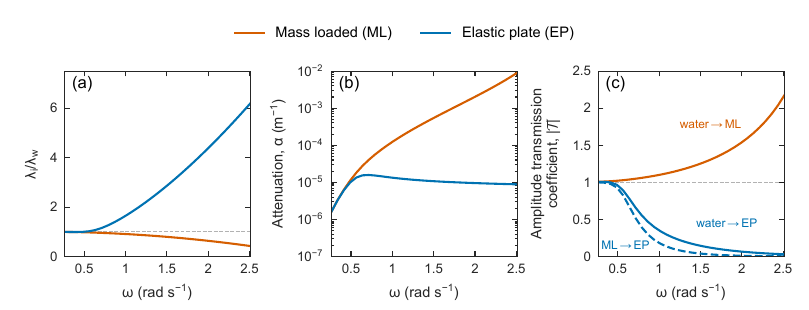}
    \caption{Solutions of the mass-loaded (orange) and elastic-plate (blue) dispersion relations against angular frequency, $\omega$, for 1\,m ice and $\Gamma = 5$\,Pa\,s\,m$^{-1}$ (other parameters in Table~\ref{tab:parameters}).
    (a) Ratio of the wavelength in ice to the open-water wavelength, $\lambda_\mathrm{i}/\lambda_\mathrm{w}$; (b) energy attenuation coefficient, $\alpha$; (c) amplitude transmission coefficient, $|\mathcal{T}|$, from open water to ice (solid; \citealt{kellerCommPureApplMath1953} for mass-loaded ice) and from mass-loaded to elastic-plate ice (dashed; \S\ref{sec:transmission}).
    Grey dashed lines in (a) and (c) mark unity.}
    \label{fig:dispersion-relations}
\end{figure}

The solutions to the dispersion relations are shown in Fig.~\ref{fig:dispersion-relations}.
At low frequencies, the wavelengths in both regimes are comparable to the open-water wavelength, so the attenuation rates are similar.
As frequency increases, the two regimes diverge, as wavelengths in the EP regime increase considerably, whereas those in the ML regime decrease.
This coincides with a strong contrast in attenuation, where the ML attenuation rate exceeds the EP rate by up to three orders of magnitude over the frequency range shown.

\subsection{Reflection and transmission at regime interfaces} \label{sec:transmission}

As shown in Fig.~\ref{fig:schematic},
we require the reflection and transmission coefficients for three interfaces, which are between open water to ML, open water to EP, and ML to EP.
An interface occurs wherever the regime changes, which is determined independently for each frequency; only the first ice edge and the first change from ML to EP in each row are treated as such (Appendix~\ref{app:amp_drop_implementation}).
Transmission is applied to waves travelling in $+x$, whereas (reflected) waves travelling in $-x$ cross interfaces without loss.

Given an $\omega$-value, the surface-elevation amplitude of an incident wave, $A_\mathrm{in}$, is transmitted to the surface-elevation amplitude $A_\mathrm{out} = |\mathcal{T}|A_\mathrm{in}$ on the far side of the interface, where $|\mathcal{T}|$ is the amplitude transmission coefficient (the modulus of the transmission coefficient $\mathcal{T}$).
The energy transmitted and reflected is found from the energy-flux condition
\begin{equation*}
    1 - |\mathcal{R}|^2 = s_{i\to j}|\mathcal{T}_{i\to j}|^2,
\end{equation*}
where $|\mathcal{R}|$ is the amplitude reflection coefficient and $s_{i\to j}$ is the intrinsic admittance~\citep{squireColdRegionsScienceandTechnology2007} of the interface from medium $i$ to medium $j$ ($i,j\in\{\mathrm{w},\mathrm{ML},\mathrm{EP}\}$), i.e., the ratio of the energy flux per unit squared surface elevation on the two sides of the interface.
The admittance between the two ice regimes therefore follows from their admittances relative to open water, $s_{\mathrm{ML}\to\mathrm{EP}} = s_{\mathrm{w}\to\mathrm{EP}}/s_{\mathrm{w}\to\mathrm{ML}}$.
The model transports the transmitted fraction of the energy, $s_{i\to j}|\mathcal{T}_{i\to j}|^2$ (\S\ref{sec:model}).

The coefficients of the three interfaces are:
\begin{equation*}
    \begin{aligned}
        &\text{open water $\to$ ML:} &
        |\mathcal{T}_{\mathrm{w}\to\mathrm{ML}}| &= \dfrac{2k_{\mathrm{ML}}^{3/2}}{k_{\mathrm{w}}^{1/2}\left(k_{\mathrm{ML}} + k_{\mathrm{w}}\right)}, &
        s_{\mathrm{w}\to\mathrm{ML}} &= \dfrac{k_{\mathrm{w}}^2}{k_{\mathrm{ML}}^2}, &
        s_{\mathrm{w}\to\mathrm{ML}}|\mathcal{T}_{\mathrm{w}\to\mathrm{ML}}|^2 &= \dfrac{4k_\mathrm{w}k_\mathrm{ML}}{(k_\mathrm{w}+k_\mathrm{ML})^2};\\[0.3cm]
        &\text{open water $\to$ EP:} &
        |\mathcal{T}_{\mathrm{w}\to\mathrm{EP}}| &= \dfrac{k_\mathrm{EP}}{k_\mathrm{w}}|\tilde{\mathcal{T}}|, &
        s_{\mathrm{w}\to\mathrm{EP}} &= \tilde{s}\,\dfrac{k_{\mathrm{w}}^2}{k_{\mathrm{EP}}^2}, &
        s_{\mathrm{w}\to\mathrm{EP}}|\mathcal{T}_{\mathrm{w}\to\mathrm{EP}}|^2 &= \tilde{s}|\tilde{\mathcal{T}}|^2;\\[0.3cm]
        &\text{ML $\to$ EP:} &
        |\mathcal{T}_{\mathrm{ML}\to\mathrm{EP}}| &= \dfrac{1}{\sqrt{\tilde{s}}}\dfrac{k_\mathrm{EP}^2}{k_\mathrm{ML}^2}, &
        s_{\mathrm{ML}\to\mathrm{EP}} &= \tilde{s}\,\dfrac{k_{\mathrm{ML}}^2}{k_{\mathrm{EP}}^2}, &
        s_{\mathrm{ML}\to\mathrm{EP}}|\mathcal{T}_{\mathrm{ML}\to\mathrm{EP}}|^2 &= \dfrac{k_\mathrm{EP}^2}{k_\mathrm{ML}^2}.
    \end{aligned}
\end{equation*}
Here, $\tilde{\mathcal{T}}$ and $\tilde{s}$ are the transmission coefficient and intrinsic admittance of the edge solution of \citet{williamsJournalofFluidsandStructures2009}, which are normalised differently from the surface-elevation amplitude.
Together, these coefficients determine the transmitted energy, $s_{i\to j}|\mathcal{T}_{i\to j}|^2$, and the amplitude transmission coefficient, $|\mathcal{T}_{i\to j}|$, at each interface.
The open-water-to-ML coefficients are from \cite{kellerCommPureApplMath1953} and have been applied to waves propagating through pancake and brash ice~\citep[][]{Wadhams1986, wadhamsJ.Geophys.Res.1991}.
The transition from ML to EP is less studied in the literature, which has focused on variations in thickness rather than transitions between regimes~\citep[e.g.,][]{bennettsJ.FluidMech.2007, kohoutJ.FluidsStruct.2007, williamsJournalofFluidsandStructures2009}.
Therefore, we assume that a fraction $(k_\mathrm{EP}/k_\mathrm{ML})^2$ of the incident energy is transmitted across it and the remainder reflected; this fraction is less than 1 because flexure lengthens and mass loading shortens the waves relative to open water (Fig.~\ref{fig:dispersion-relations}a).
The assumption has the correct limit of no reflection as the two regimes coincide ($k_\mathrm{EP}\to k_\mathrm{ML}$), and, since the wavenumber contrast between the two ice regimes exceeds that between open water and either regime, it reflects more energy than the open-water-to-EP edge at every frequency, e.g., 64\,\% against 4\,\% of the incident energy at $\omega = 0.94$\,rad\,s$^{-1}$ ($T = 6.7$\,s) for 1\,m ice (Appendix~\ref{app:pitt}).

Figs.~\ref{fig:dispersion-relations}c and \ref{fig:amp_drop_transmission}c show the amplitude transmission coefficient, $|\mathcal{T}|$, rather than the energy.
At the open-water-to-EP edge $|\mathcal{T}|^2 = 0.16$ at this frequency although only 4\,\% of the energy is reflected, because the elastic plate carries more energy flux per unit squared elevation.
With $s_{\mathrm{ML}\to\mathrm{EP}}$ from the two regimes, this fraction sets the amplitude transmission coefficient $|\mathcal{T}_{\mathrm{ML}\to\mathrm{EP}}|$ above.
Because $s_{\mathrm{w}\to\mathrm{ML}} < 1$ for mass-loaded ice, the surface-elevation amplitude can increase across an interface ($|\mathcal{T}| > 1$) even though the transmitted energy, $s_{i\to j}|\mathcal{T}_{i\to j}|^2$, does not exceed the incident energy.
Therefore, the fraction of energy reflected at an interface is $|\mathcal{R}|^2 = 1 - s_{i\to j}|\mathcal{T}_{i\to j}|^2$, which depends on the energy transmitted rather than on $|\mathcal{T}|$ alone.
As $\omega$ decreases, $|\mathcal{T}|$ approaches unity at all three interfaces, and long waves are barely reflected.
At high frequencies, the interfaces differ strongly: reflection is weak at the open-water-to-ML interface, but substantially stronger at the open-water-to-EP and ML-to-EP interfaces.
Thus, high-frequency waves penetrate more easily into broken ice than through consolidated ice, which can offset the stronger attenuation within the ML regime.

\subsection{Wave--ice interaction model}\label{sec:model}

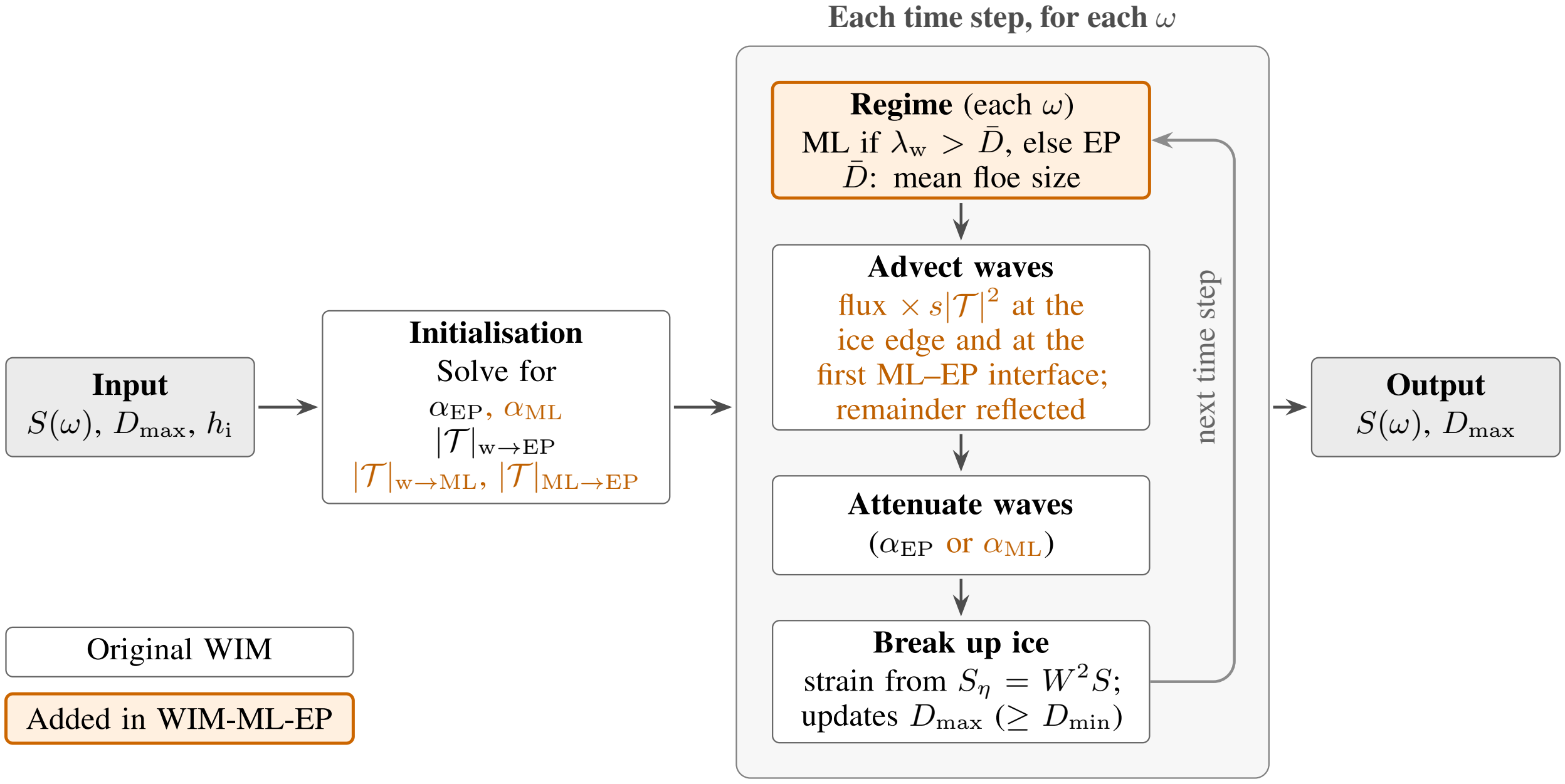
\begin{figure}[!htb]
    \centering
    \resizebox{\linewidth}{!}{\input{figures/flow_chart_v2}}
    \caption{Flow chart of the original WIM \citep{williamsOceanModelling2013a,williamsOceanModelling2013b} and of the modified model, WIM-ML-EP.
    Steps of the original WIM are shown in black, and those added in WIM-ML-EP in orange. The steps in the shaded box are applied at each time step in each grid cell. The strain used in the breakup criterion is computed from the surface-elevation spectrum, $S_\eta = W^2 S$, where $S$ is the transported spectrum (\S\ref{sec:elevation}). Advection and the transmission at interfaces are described in Appendix~\ref{app:amp_drop_implementation}.}
    \label{fig:flow_chart}
\end{figure}

We modify the ``original'' WIM of \citet{williamsOceanModelling2013a, williamsOceanModelling2013b}, which couples the propagation of waves with the wave-induced breakup of sea ice (Fig.~\ref{fig:flow_chart}).
Waves are described by a phase-averaged spectrum, $S(\omega;\,x,t)$, normalised by $\rho_\mathrm{w}g$ so that in open water $\int_0^\infty S\,\mathrm{d}\omega = \langle\eta^2\rangle$ is the variance of the surface elevation~\citep{holthuijsen2007}.
In ice (broken or consolidated), $S$ is the energy transported at the group velocity, which is the quantity conserved at interfaces (\S\ref{sec:transmission}), and not the spectrum of the surface elevation, $S_\eta$, which is recovered from it (see \S\ref{sec:elevation}; in open water $S = S_\eta$).

As in \citet{williamsOceanModelling2013a, williamsOceanModelling2013b}, one-dimensional wave propagation is assumed.
The original WIM transports only the forward-propagating spectrum, so here we write $S = S^+ + S^-$, where $S^+$ propagates in $+x$ (further into the ice cover) and $S^-$ in $-x$, carrying the energy reflected at interfaces.
Within a region of uniform properties, the forward-propagating component evolves according to the energy-balance equation
\begin{equation}\label{eq:wave_energy_balance}
    \frac{1}{c_g}\frac{\partial S^+}{\partial t} + \frac{\partial S^+}{\partial x} = -\alpha\,S^+,
\end{equation}
where $c_g$ is the group velocity and $\alpha$ is the energy attenuation rate (\S\ref{sec:sol_disp_rel}).
The backward-propagating component, $S^-$, obeys the same equation with the sign of the advection term reversed.
Each frequency evolves independently, and the source terms of spectral wave models, namely wind input, nonlinear spectral interactions and dissipation by wave breaking~\citep{ardhuinJ.Phys.Oceanogr.2010}, are neglected to focus on the role of sea ice.

At an interface between media 1 and 2 (open water, broken ice or consolidated ice), a fraction of the energy flux crossing the interface is transmitted and the remainder is reflected.
Using the coefficients of \S\ref{sec:transmission}, the forward-propagating energy leaving the interface on side 2 is
\begin{equation*}
    S^{+}_2 = s_{1\to2}|\mathcal{T}_{1\to2}|^2\,S^{+}_1,
\end{equation*}
where $S^{+}_1$ is the incident energy on side 1.
The remainder, $|\mathcal{R}|^2S^{+}_1$ with $|\mathcal{R}|^2 = 1 - s_{1\to2}|\mathcal{T}_{1\to2}|^2$, is added to the backward-propagating energy $S^{-}_1$ on side 1, so that the energy is conserved.
The rule is applied to the flux through the face between two cells, so each spectral component is reduced once at the interface, independently of the grid spacing and time step (Appendix~\ref{app:amp_drop_implementation}).

The algorithms of the original WIM and of the modified model, which we call WIM-ML-EP after its mass-loaded and elastic-plate regimes, are presented as a flow chart in Fig.~\ref{fig:flow_chart}, with the steps added in WIM-ML-EP shown in orange.
As input, the model takes an initial wave spectrum, the ice thickness, $h_\mathrm{i}$, and the maximum floe diameter, $D_{\max}$, of each cell, whose initial value is $D_\mathrm{init}$.
The mean floe diameter, $\bar{D}$, follows from $D_{\max}$ (\S\ref{sec:breakup}).
The wavenumbers of the three regimes and the coefficients of the three interfaces (\S\ref{sec:transmission}) depend only on the ice thickness, so they are computed once, at initialisation.
At each time step, the model follows a three-step procedure: (i) advection; (ii) attenuation; and (iii) wave-induced ice breakup.
As shown by \cite{williamsOceanModelling2013b}, Eq.~\eqref{eq:wave_energy_balance} can be solved by separating advection and attenuation: the wave energy is first advected and then attenuated according to the distance travelled by each spectral component.
The surface-elevation spectrum obtained from the attenuated spectrum (\S\ref{sec:elevation}) is used to evaluate the breakup criterion (\S\ref{sec:breakup}).
When the criterion is met, the maximum floe size, $D_{\max}$, and hence the mean floe diameter, $\bar{D}$, are updated immediately, and the regime of each frequency is set from the new $\bar{D}$ at the next step.

In the original WIM, the transmission at the edge of consolidated ice enters only through the scaling $W$ of the surface elevation used in the breakup criterion (\S\ref{sec:elevation}); the transported spectrum is not reduced at the edge, and no energy is reflected.
We modify the original WIM by applying the transmission and reflection at each interface to the propagating waves, and by allowing the ice to switch between the ML and EP regimes, according to the mean floe size relative to the open-water wavelength (\S\ref{sec:prelim}), as it breaks.
The numerical advection scheme is otherwise unmodified from the WIM code of \cite{williamsOceanModelling2013a}.
The implementation of the wave transmission in WIM-ML-EP is described in Appendix~\ref{app:amp_drop_implementation}.

\subsection{Surface elevation}\label{sec:elevation}

The breakup criterion and the wave height depend on the surface elevation of the ice, which differs from the transported spectrum, $S$, because the energy carried per unit squared elevation differs between media.
In both models the surface-elevation spectrum is obtained from the transported spectrum, irrespective of direction, as
\begin{equation}\label{eq:S_eta}
    S_\eta(\omega) = W^2(\omega)\,\bigl(S^+(\omega) + S^-(\omega)\bigr).
\end{equation}
In the original WIM, $S$ is the open-water spectrum, attenuated but not reduced at the edge, and $W = |\mathcal{T}_{\mathrm{w}\to\mathrm{EP}}|$ is the amplitude transmission coefficient from open water into the ice, i.e., the response of the ice to a wave of unit amplitude in the surrounding water~\citep[Eq.~8]{williamsOceanModelling2013a}.
In WIM-ML-EP, $S$ is the transported energy, and $W^2 = 1/s_{\mathrm{w}\to j}$, the inverse of the admittance from open water to regime $j$ (\S\ref{sec:transmission}).
Then the surface-elevation spectrum is multiplied by $|\mathcal{T}|^2$ across every interface, consistent with $A_\mathrm{out}=|\mathcal{T}|A_\mathrm{in}$, and for a consolidated cover the two models give the same surface-elevation spectrum, although their transported spectra differ (Appendix~\ref{app:elevation}).

For what follows, it will be convenient to define the spectral moments of $S_\eta$ as~\citep{williamsOceanModelling2013a}
\begin{equation*}
    m_n = \int_0^\infty \omega^n S_\eta(\omega)\,\mathrm{d}\omega.
\end{equation*}
The zeroth moment, $m_{0}$, is used to calculate the variance of the surface elevation as $\langle\eta^2\rangle = m_0$, and the significant wave height as $H_s = 4\sqrt{m_0}$.

\subsection{Wave-induced breakup}\label{sec:breakup}

Wave-induced breakup follows the strain criterion of \citet[][model B]{williamsOceanModelling2013a}.
In each cell, the waves bend the ice and impose a flexural strain.
If large strains are likely enough, the ice breaks and the maximum floe diameter becomes half a wavelength; in \citet{williamsOceanModelling2013a} this maximum sets a parameterised floe size distribution, which we use only to obtain the mean floe diameter that sets the regime.
We compute the variance of the strain from the surface-elevation spectrum, compare it with a critical strain, and, if it is exceeded, reduce the maximum floe diameter and hence the mean floe diameter.

Treating the ice as a thin plate, the flexural strain at its surface is $\varepsilon = (h_\mathrm{i}/2)\,\partial^2\eta/\partial x^2$~\citep{dumontJ.Geophys.Res.2011}, so a wave of surface amplitude $A$ and wavenumber $k_\mathrm{i}$ imposes a strain of amplitude $E A$, with $E(\omega) = [\mathrm{Re}(k_\mathrm{i})]^2 h_\mathrm{i}/2$, noting that the real part of the complex wavenumber sets the wavelength, and its imaginary part the attenuation (\S\ref{sec:sol_disp_rel}).
The variance of the strain is then
\begin{equation*}
    m_0[\varepsilon] = \int_0^\infty E^2(\omega)\,S_\eta(\omega)\,\mathrm{d}\omega,
\end{equation*}
where $k_\mathrm{i}$ is the wavenumber of the regime that applies at each frequency in the cell ($k_\mathrm{ML}$ or $k_\mathrm{EP}$; always $k_\mathrm{EP}$ in the original WIM).
If the strain maxima follow a Rayleigh distribution, the probability that the maximum strain exceeds the critical strain, $\varepsilon_c$, is $\mathbb{P}(\varepsilon_{\max} > \varepsilon_c) = \exp\bigl(-\varepsilon_c^2/(2m_0[\varepsilon])\bigr)$.
The ice breaks when this probability is at least $\mathbb{P}_c = e^{-1}$, that is, when $m_0[\varepsilon] \geq \varepsilon_c^2/2$.
The critical strain is $\varepsilon_c = \sigma_c/Y = 4.99\times10^{-5}$, where $\sigma_c \approx 0.27$\,MPa is the flexural strength for a brine volume fraction of 0.1, as in \citet{williamsOceanModelling2013a}.

When the criterion is met in a cell at time $t$, the maximum floe diameter after one time step, $\Delta t$, becomes
\begin{equation*}
    D_{\max}(t+\Delta t) = \min\bigl\{D_{\max}(t),\ \max(\lambda_\mathrm{i}/2,\ D_{\min})\bigr\},
\end{equation*}
where $\lambda_\mathrm{i}$ is the wavelength in the ice, in the regime of the cell, at the mean period, $T_m$, of the transported spectrum $S$.
Breakup is instantaneous, and $D_{\max}$ does not subsequently increase, as refreezing is not modelled.

The ice regime (ML or EP) depends on the mean floe diameter, $\bar{D}$, which is the mean of the split power-law floe size distribution of \citet{williamsOceanModelling2013b}, in which the number of floes larger than $D$ scales as $D^{-\gamma}$ between $D_{\min}$ and $D_{\max}$, with $\gamma \approx 1.85$~\citep{toyotaDeepSeaResearchPartII:TopicalStudiesinOceanography2011}; unbroken ice ($D_{\max} = D_{\mathrm{init}}$) is taken to be of uniform floe size, $\bar{D} = D_{\max}$.
With $D_{\min} = 2$\,m, any broken cell has $\bar{D} < 4.3$\,m, below the shortest open-water wavelength (9.8\,m at $T = 2.5$\,s), so the broken ice is mass loaded at every frequency (\S\ref{sec:prelim}) however large its $D_{\max}$.
Therefore, further breakup within the MIZ changes $D_{\max}$ but not the regime, and the waves are affected only by where the consolidated edge lies.

\section{Model configuration and experimental design}\label{sec:config}

The ice thickness is set to be uniform within each simulation, which isolates the floe diameter effects.
The cell widths are $\Delta{}x=100$\,m for the short-duration no-breakup simulations used to analyse transmission and apparent attenuation, where the decay of short waves must be resolved, and $\Delta{}x=1$--2\,km for the long-duration breakup simulations, where the quantity of interest is the position of the breakup front.
Each simulation is run for a duration (model time) of 12--48\,h, long enough to reach a steady state in which the wave field and, in the breakup simulations, the length of broken ice (the MIZ width) no longer change.
A convergence test with cells from 100\,m to 2\,km, in which the time step changes with the cell width, changed the steady MIZ widths by at most 1.3\,km (Table~\ref{tab:grid}, Appendix~\ref{sec:parameters}).
The grid, domain length and duration of the simulations of each figure, and the remaining parameters, are listed in Table~\ref{tab:parameters} (Appendix~\ref{sec:parameters}).

The time step is $\Delta t = \mathcal{C}\,\Delta x/\max(c_g)$, from the Courant--Friedrichs--Lewy condition with Courant number $\mathcal{C} = 0.7$~\citep{williamsOceanModelling2013b}, where $\max(c_g)$ is the deep-water group speed of the longest wave ($T = 23.8$\,s); for example, $\Delta t \approx 38$\,s at $\Delta x = 1$\,km.
The wave spectrum is discretised at 31 frequencies, with periods from 2.5 to 23.8\,s (Appendix~\ref{sec:parameters}).
Both boundaries of the domain are open, so that waves reaching either boundary leave the domain without reflection.
Waves enter at the open-water boundary with an incident Bretschneider spectrum~\citep{bretschneider1959wave} travelling in the positive $x$-direction, that is
\begin{equation*}
    S_{\mathrm{w}}^{+}(\omega)=\frac{5}{16} H_{s,0}^{+\,2}\,\frac{\omega_p^4}{\omega^5}\,\exp\!\left[-\frac{5}{4}\left(\frac{\omega_p}{\omega}\right)^{4}\right],
\end{equation*}
where $H_{s,0}^{+}$ is the incident significant wave height and $\omega_p = 2\pi/T_p$ is the peak angular frequency.
Unless stated otherwise, $H_{s,0}^{+} = 1$\,m, $T_p = 7$\,s and $h_\mathrm{i} = 1$\,m.
The ice cover has 100\,\% concentration, so each cell is either open water or fully ice covered and only the ice-covered dispersion relation is used once wave energy has entered the ice.

The simulations are of two kinds, as summarised in Table~\ref{tab:sims}.
In the first, breakup is disabled and the ice has a prescribed floe diameter, to isolate the effects of transmission and of the change of regime.
The consolidated and broken simulations are homogeneous covers of 500\,m and 2\,m floes, with WIM-ML-EP.
Which regime applies to each frequency follows from the rule of \S\ref{sec:prelim}, i.e., broken ice is mass loaded at every frequency, and consolidated ice is an elastic plate where the open-water wavelength is shorter than 500\,m ($\omega \gtrsim 0.35$\,rad\,s$^{-1}$, $T \lesssim 18$\,s) and mass loaded otherwise.
The baseline simulation is the original WIM on a consolidated cover, which has no transmission loss or reflection, and so provides a reference for dissipation alone.
As in WIM-ML-EP, scattering is switched off, so the baseline differs from the published WIM~\citep{williamsOceanModelling2013b}, in which scattering strongly attenuates short waves.
The 2\,m floe diameter of the broken simulation is the minimum floe diameter, $D_{\min}$, used in all simulations.
It exceeds the largest ice thickness simulated (1.7\,m), so floes are never narrower than they are thick, and it is smaller than the shortest open-water wavelength ($\lambda_\mathrm{w} = 9.8$\,m at $T = 2.5$\,s), so that broken ice can be mass loaded at every frequency.

In the second kind of simulation, breakup is enabled and the ice starts as a consolidated cover ($D_\mathrm{init} = 500$\,m), so that the breakup front and the resulting MIZ evolve with the waves.
WIM-ML-EP, with the damping parameter $\Gamma = 5$\,Pa\,s\,m$^{-1}$ fitted to broken-ice observations (Appendix~\ref{app:damping_fit}), is compared with three alternatives: the original WIM with its fitted damping parameter ($\Gamma = 13$\,Pa\,s\,m$^{-1}$), the original WIM with $\Gamma$ raised to 38\,Pa\,s\,m$^{-1}$ so that its steady MIZ width matches that of WIM-ML-EP, and WIM-ML-EP with no transmission loss at the ML--EP interface.

\begin{table}[!htb]
    \centering
    \caption{Simulations conducted. Breakup is disabled in the first three, which have prescribed floe diameters. The \textit{Breakup} simulation is repeated for a range of peak periods, ice thicknesses and values of $\Gamma$ (\S\ref{sec:miz_sensitivity}).}
    \label{tab:sims}
    \small
    \begin{tabular}{l c c c c }
    \hline
    \textbf{Simulation} & \textbf{Model} & Damping $\Gamma$ [Pa\,s\,m$^{-1}$] & $D_{\mathrm{init}}$ [m] & \textbf{Breakup} \\
    \hline
    Baseline & WIM & 5 & 500 & No \\
    Consolidated & WIM-ML-EP & 5 & 500 & No \\
    Broken & WIM-ML-EP & 5 & 2 & No \\
    Breakup & WIM-ML-EP & 5 & 500 & Yes \\
    Breakup, baseline & WIM & 13 (38 tuned) & 500 & Yes  \\
    Breakup, no ML--EP energy loss & WIM-ML-EP & 5 & 500 & Yes  \\
    \hline
    \end{tabular}
\end{table}

\section{Results}\label{sec:results}

\subsection{Wave propagation in broken and consolidated ice}\label{sec:results_propagation}

\begin{figure}[!htb]
    \centering
    \includegraphics[width=\linewidth]{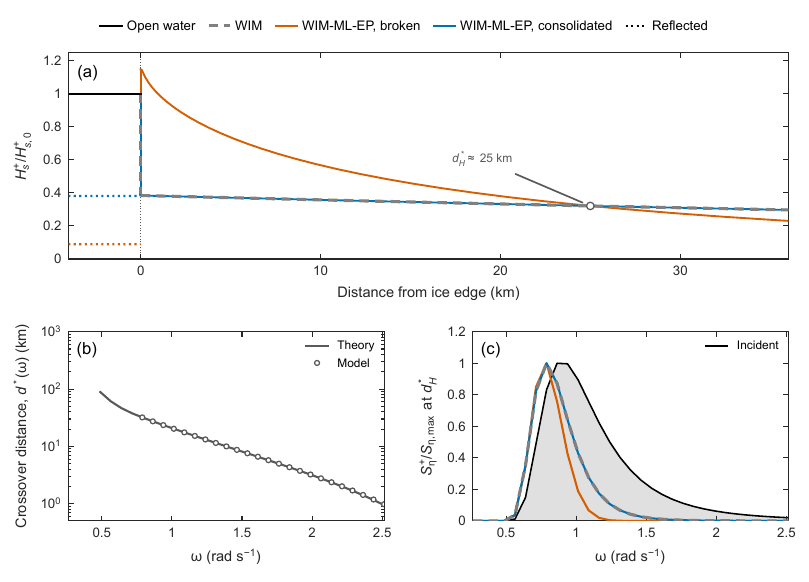}
    \caption{Steady wave propagation into broken and consolidated ice, without breakup.
    (a)~Forward significant wave height of the surface elevation, normalised by its incident value, $H_s^{+}/H_{s,0}^{+}$, for WIM-ML-EP with a broken (orange) and a consolidated (blue) cover and for the original WIM (grey dashed, under the consolidated curve); open water in black. Dotted lines in open water show the reflected waves, $H_s^{-}/H_{s,0}^{+}$. The circle marks the distance at which the two wave heights cross, $d^*_H$.
    (b)~Crossover distance of each spectral component, $d^*(\omega)$, in the $T_p = 7$\,s simulations: Eq.~\eqref{eq:crossover} with the coefficients of Fig.~\ref{fig:dispersion-relations} (line), and the distance at which the broken and consolidated $S_\eta^{+}(\omega)$ cross in the simulations (points).
    (c)~Surface-elevation spectra, $S_\eta^{+}$, at $d^*_H$, normalised by their maxima; the incident spectrum is shaded.}
    \label{fig:illustrative_example}
\end{figure}

Figure~\ref{fig:illustrative_example} illustrates how reflection/transmission at the ice edge shape the waves entering the three covers of Table~\ref{tab:sims} that do not actively break up (the baseline, consolidated and broken simulations), for an incident wave field with $H_s=1$\,m and $T_p=7$\,s.
All wave heights are those of the surface elevation (\S\ref{sec:elevation}), normalised by the incident value, at steady state.

At the ice edge, in the consolidated case the significant wave height falls to 0.38 times the incident significant wave height, whereas in the broken case it rises to 1.15 times its incident value (Fig.~\ref{fig:illustrative_example}a).
Consolidated ice reflects most of the short-period energy, such that the reflected wave field has a significant wave height of 0.39 times that of the incident field and about 15\,\% of the incident energy integrated over the spectrum (at the peak frequency the edge reflects only 2\,\%, and the reflection rises to 18\,\% at $T = 5$\,s and more at shorter periods).
Broken ice reflects only about 1\,\% of the incident energy (a reflected significant wave height of 0.09 times that of the incident field), and the transmitted waves have a shorter wavelength, so the same energy flux corresponds to a larger surface-elevation amplitude ($|\mathcal{T}|>1$ because $s_{\mathrm{w}\to\mathrm{ML}}<1$; \S\ref{sec:transmission}).
The baseline curve coincides with the consolidated one (to within $2\times10^{-4}$): the original WIM reflects no energy, but it scales the surface elevation at the edge by $|\mathcal{T}_{\mathrm{w}\to\mathrm{EP}}|$ and attenuates at the same rate, so the two give the same surface elevation (\S\ref{sec:elevation}).

The significant wave height attenuates with distance into the two ice covers (consolidated and broken) at very different rates.
For the consolidated case, the normalised wave height attenuates from 0.38 to 0.31 over 30\,km, whereas in the broken case it attenuates from 1.15 to 0.27 over the same distance.
Thus, the waves are larger in broken ice from the ice edge until the distance at which the two wave heights cross, $d^*_H\approx 25$\,km (where $H_s^{+}/H_{s,0}^{+}=0.32$), after which the waves are larger in the consolidated ice.
At each frequency, a crossover distance $d^*(\omega)$ follows from the transmission and attenuation of the two regimes, with
\begin{equation}\label{eq:crossover}
    d^*(\omega) = \frac{\ln\left(|\mathcal{T}_{\mathrm{w}\to\mathrm{ML}}|^2/|\mathcal{T}_{\mathrm{w}\to\mathrm{EP}}|^2\right)}{\alpha_\mathrm{ML} - \alpha_\mathrm{EP}}
\end{equation}
the distance at which the stronger attenuation in broken ice has removed the larger wave height it gained at the edge.
It decreases steeply with frequency, from about 24\,km near the spectral peak, close to $d^*_H$ because the wave height is dominated by the peak, to 1\,km at the highest frequencies, and the simulations agree with it (Fig.~\ref{fig:illustrative_example}b).

The two covers (broken and consolidated) therefore reduce the wave height in different places.
In consolidated ice the wave height falls at the edge, where 15\,\% of the incident energy is reflected and the elastic plate carries more energy per unit squared elevation (\S\ref{sec:transmission}), and then decays slowly, whereas in broken ice it rises at the edge and then decays rapidly along the transect.
Figure~\ref{fig:illustrative_example}c compares the spectra at $d^*_H$, where the two wave heights are equal.
Both peak at longer periods than the incident spectrum (0.86\,rad\,s$^{-1}$, $T\approx7.3$\,s, the model frequency nearest $\omega_p = 2\pi/T_p = 0.90$\,rad\,s$^{-1}$), at about 0.79\,rad\,s$^{-1}$ ($T\approx8$\,s).
They differ in the high-frequency tail, where the broken spectrum has almost no energy above 1.2\,rad\,s$^{-1}$ ($T < 5.2$\,s; 0.2\,\% of the variance), whereas the consolidated spectrum retains 6\,\% (the incident spectrum has 32\,\%), because short waves are attenuated progressively in broken ice but reflected at the edge of consolidated ice.

\subsection{Coupled wave propagation and ice breakup}\label{sec:results_breakup}

\begin{figure}[!htb]
    \centering
    \includegraphics[width=\linewidth]{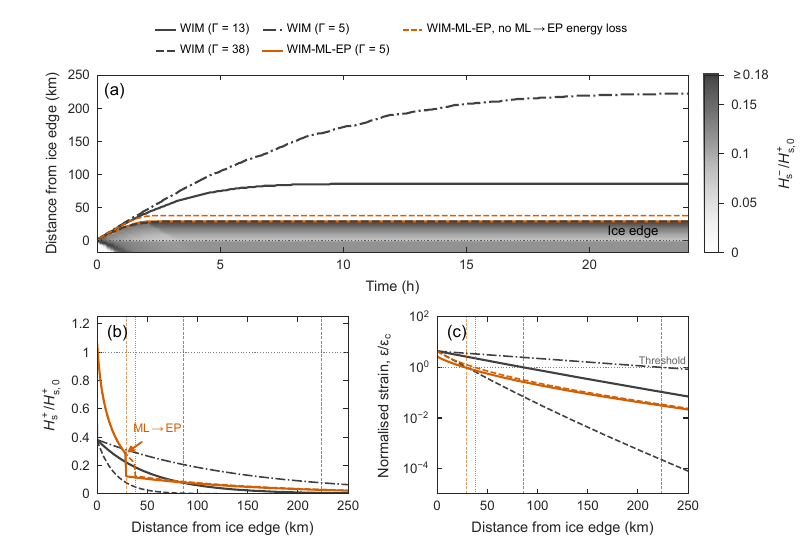}
    \caption{Progressive breakup of an initially consolidated ice cover.
    WIM-ML-EP is compared with the original WIM at the fitted ($\Gamma=13$) and tuned ($\Gamma=38$\,Pa\,s\,m$^{-1}$) damping (\S\ref{sec:config}); dashed orange curves show WIM-ML-EP without the transmission loss at the ML--EP interface.
    (a)~Time--distance map of the reflected significant wave height, $H_s^{-}/H_{s,0}^{+}$ (WIM-ML-EP), against distance from the initial ice edge (dotted grey line), with the consolidated-ice edge of each model (lines).
    (b)~Steady-state forward significant wave height normalised by the incident value, $H_s^{+}/H_{s,0}^{+}$, against distance into the ice.
    (c)~Steady-state normalised strain, $\varepsilon/\varepsilon_c$ (the strain unbroken ice would experience relative to the breaking threshold); vertical lines mark the steady MIZ widths.
    The arrow in (b) marks the drop in wave height of WIM-ML-EP across the ML--EP interface (the consolidated edge).}
    \label{fig:ice_cover_over_time}
\end{figure}

We now enable the breakup in the model to explore the effects of WIM-ML-EP on the extent of a wave-induced breakup, which we interpret as the MIZ width.
Simulations are initialised with a consolidated ice cover ($D_{\mathrm{init}} = 500$\,m) and the consolidated proportion of the ice cover will, therefore, retreat dynamically as the mean floe diameter, $\bar{D}$, decreases in response to breakup.
The incident wave field is again characterised by $H_s = 1$\,m and $T_p = 7$\,s.
The MIZ is defined by the cells in which breakup has reduced the maximum floe diameter below its initial value ($D_{\max} < D_{\mathrm{init}}$), and its width is quantified by the distance between the ice edge and consolidated edge ($d_{\mathrm{MIZ}}=\sum_{i:\,D_{\max,i}<D_{\mathrm{init}}}\Delta x$).

Figure~\ref{fig:ice_cover_over_time}a shows the evolution of the reflected wave height, $H_s^{-}/H_{s,0}^{+}$, as the ice cover undergoes progressive breakup.
Once the MIZ has reached its steady width (after about 2\,h), the reflected wave height is greatest just outside the consolidated edge (about 0.18 of the incident value) and decreases across the MIZ to about 0.08 just inside the ice edge, as the reflected waves are damped crossing the broken ice.
Seaward of the ice edge, the reflection from the ice edge is added, and the reflected wave height in the open water is about 0.12 of the incident value.
The consolidated edge is the last interface the waves meet, so the reflected field is confined to the MIZ and the open water.

The MIZ expands from the initial ice edge until the waves that reach the consolidated ice can no longer break it, and then stays at a steady width (lines in Fig.~\ref{fig:ice_cover_over_time}a).
In WIM-ML-EP the MIZ reaches its steady width of 29\,km in about 2\,h.
The original WIM with the fitted damping gives a MIZ three times wider (86\,km), which takes about five times as long to form.
Raising the baseline damping to $\Gamma = 38$\,Pa\,s\,m$^{-1}$ gives the same steady MIZ width as WIM-ML-EP, and the MIZ also forms at about the same rate.
Thus, after tuning the damping parameter, the MIZ width alone cannot distinguish the two models, but their wave fields differ (Fig.~\ref{fig:ice_cover_over_time}b).
In WIM-ML-EP, the forward wave height decreases through the MIZ and then falls across the consolidated edge to 0.43 times its value just seaward of the edge, whereas the baseline curves decay smoothly from the ice edge.
At 100\,km, WIM-ML-EP retains a wave height of 0.07 of the incident value, whereas the tuned baseline, whose damping is 2.9 times the fitted value, has attenuated the waves to 0.002, so matching the MIZ width by raising $\Gamma$ over-attenuates the waves that continue into the consolidated ice.
The energy lost at the ML--EP interface also shortens the MIZ: without it (dashed orange curves) the steady width is 38\,km instead of 29\,km.
The wave height still falls across the consolidated edge in that run, though by less (to 0.57 rather than 0.43 times its value just seaward of the edge), because the same energy flux corresponds to a smaller surface elevation in consolidated ice (\S\ref{sec:elevation}); the drop in WIM-ML-EP combines this with the energy reflected.
In each case the normalised strain (Fig.~\ref{fig:ice_cover_over_time}c) crosses one at the steady edge of the broken ice.

\subsubsection{Sensitivity of MIZ widths}\label{sec:miz_sensitivity}

\begin{figure}[!htb]
    \centering
    \includegraphics[width=\linewidth]{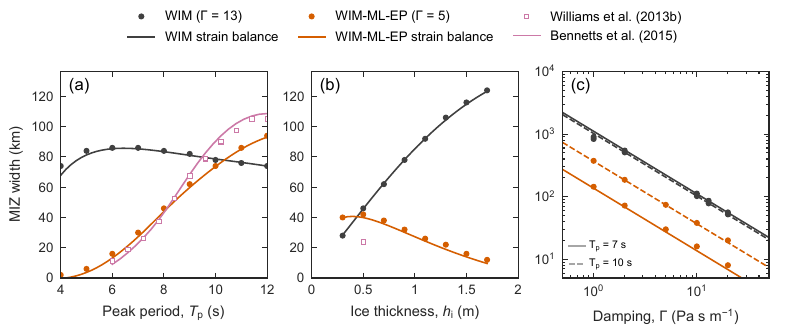}
    \caption{Sensitivity of the MIZ width (the distance from the ice edge over which waves break the initially consolidated ice) to the wave period, ice thickness, and damping, for the original WIM and WIM-ML-EP.
    Markers show the model runs and lines show the strain balance of \citet{bennettsAnn.Glaciol.2015} using each model's attenuation and transmission, with the strain computed from the surface-elevation variance.
    (a)~MIZ width against peak period $T_p$ for $h_\mathrm{i}=1$\,m (the WIM-ML-EP width at $T_p=4$\,s is below one 2\,km cell and not resolved).
    Squares show the WIM of \citet{williamsOceanModelling2013b} and the solid pink line shows the idealised model of \citet{bennettsAnn.Glaciol.2015}.
    Their runs have ice concentration $c=0.75$ and $h_\mathrm{i}=0.5$\,m, so their widths are multiplied by $c$ to give the equivalent full-cover width.
    (b)~MIZ width against ice thickness for $T_p=7$\,s.
    The square is the published WIM result at $T_p=7$\,s and $h_\mathrm{i}=0.5$\,m, scaled by $c$ as in (a).
    (c)~MIZ width against $\Gamma$ (log--log) for $h_\mathrm{i}=1$\,m, with $T_p=7$\,s (solid) and 10\,s (dashed).
    }
    \label{fig:miz_width_senstivity}
\end{figure}

At $H_s = 1$\,m, the baseline MIZ width is nearly independent of the peak period (74 to 86\,km for $T_p = 4$ to 12\, s; dark grey line in Fig.~\ref{fig:miz_width_senstivity}a).
This is consistent with the attenuation rates in the elastic-plate regime, which vary only weakly across these periods (Fig.~\ref{fig:dispersion-relations}b).
In WIM-ML-EP, the MIZ width depends strongly on $T_p$, increasing from about 6\,km at 5\,s to 94\,km at 12\,s (at 4\,s it is narrower than one 2\,km cell and is not resolved), and exceeding the baseline for $T_p \geq 11$\,s.
This sensitivity arises because both transmission losses and attenuation in the broken ice regime preferentially reduce short-period wave energy, limiting wave penetration and the subsequent breakup of sea ice.
On the other hand, longer-period waves experience weaker attenuation and smaller transmission losses, allowing them to propagate farther into the ice cover and generate substantially wider MIZs.
The increase with $T_p$ resembles that of the published WIM~\citep{williamsOceanModelling2013b}, which includes scattering, although the comparison depends on the concentration scaling of its widths.
For incident waves of $H_s = 4$\,m (not shown), the widths are larger, but the contrast between the models is the same, as the baseline width is nearly independent of the period (158 to 178\,km), whereas the WIM-ML-EP width increases from 10\,km at 4\,s to 310\,km at 12\,s and exceeds the baseline for $T_p \geq 9$\,s.
Increasing $H_s$ from 1 to 4\,m widens the WIM-ML-EP MIZ by factors of 3 to 4 for $T_p \geq 5$,s, and the baseline MIZ by a factor of about 2.

The dependence on ice thickness is opposite in the two models (Fig.~\ref{fig:miz_width_senstivity}b).
In the baseline simulation, the MIZ width increases with thickness, from 28\,km at 0.3\,m to 124\,km at 1.7\,m, as the strain per unit surface elevation, $E = [\mathrm{Re}(k_\mathrm{i})]^2h_\mathrm{i}/2$ (\S\ref{sec:breakup}), increases with thickness at the energetic periods (by a factor of 1.8 from 0.3 to 1.7\,m at $T = 7$\,s), although less than in proportion, because the waves lengthen in thicker ice~\citep{dumontJ.Geophys.Res.2011}.
In WIM-ML-EP, the width is about 40\,km for ice up to 0.5\,m thick and decreases to 12\,km at 1.7\,m, so ice thicker than about 0.5\,m is broken over a shorter distance despite the larger strain (below 0.5\,m the width changes by only one grid cell).
This is consistent with the stronger attenuation in the broken part of the cover and the stronger reflections from thicker ice (Appendix~\ref{app:dispersion_relation}) outweighing the increase in strain.
The sweep stops at 1.7\,m because the mass-loaded dispersion relation has no propagating waves above the cut-off frequency $\omega_c = \sqrt{g\rho_\mathrm{w}/(\rho_\mathrm{i}h_\mathrm{i})}$, at which the mass-loaded wavenumber becomes infinite (Eq.~\eqref{eq:dispersion-relation} with $F = 0$;~\citealt[][\S B.4.1]{Wadhams1986}), which falls within the modelled frequency range (periods down to 2.5\,s) for thicker ice.

The width scales as $1/\Gamma$ in both models (Fig.~\ref{fig:miz_width_senstivity}c). For the baseline, the widths for $T_p = 7$ and 10\,s differ by less than 15\,\% at every $\Gamma$ (at $\Gamma = 13$\,Pa\,s\,m$^{-1}$ the widths lie between 74 and 86\,km for $T_p = 4$ to 12\,s), whereas for WIM-ML-EP they differ by a factor of about 2.5 (29\,km at $T_p = 7$\,s), so $\Gamma$ sets the magnitude of the MIZ width and not its dependence on the peak period.

The trends in Fig.~\ref{fig:miz_width_senstivity} can be explained with the strain balance of \citet{bennettsAnn.Glaciol.2015}, which we apply here to the original WIM and to WIM-ML-EP (lines in Fig.~\ref{fig:miz_width_senstivity}).
In this balance, the MIZ width is the distance into the ice at which the strain imposed on the first unbroken ice by the steady, attenuated wave spectrum falls to the breaking threshold.
\citet{bennettsAnn.Glaciol.2015} used attenuation by scattering, which depends on floe size, so they had to solve for the MIZ width and the maximum floe size together.
In WIM-ML-EP, all broken ice is in the ML regime at every frequency (\S\ref{sec:breakup}), so the attenuation in the MIZ does not depend on how far the floes have broken, and in the original WIM the attenuation does not depend on floe size at all.
Therefore, the MIZ width  follows directly from the attenuation rates and, for WIM-ML-EP, from the transmission at the ice edge and at the consolidated edge.
The strain balance reproduces the simulated MIZ widths to within a few percent in most runs, and to within 20\,\% where the MIZ is only a few grid cells wide.

Because the strain balance is quick to evaluate, we use it, rather than further simulations, to find which differences between the two models set the MIZ width, changing one difference at a time.
At $T_p = 7$\,s the strain balance gives MIZ widths of 85\,km for the original WIM and 27\,km for WIM-ML-EP.
The stronger attenuation in the broken ice of the MIZ narrows it by about 140\,km, partly offset by the lower fitted damping ($\Gamma = 5$ against 13\,Pa\,s\,m$^{-1}$), which widens it by about 80\,km.
The energy lost at the consolidated edge narrows the MIZ by up to about 10\,km, consistent with the simulation without this loss (38 against 29\,km).
The transmission at the ice edge changes the width by only 4\,km, because almost all the energy enters the broken ice, and a simulation without the transmission loss at the ice edge gives the same width (29\,km).

\subsection{Apparent attenuation}\label{sec:apparent}

To relate these theoretical predictions to observations, we treat the model output as synthetic data and estimate the resulting \textit{apparent attenuation}.
Apparent attenuation rates cannot necessarily be directly inferred from the theoretical solutions, as our model includes wave advection and reflection/transmission at transitions between regimes, which deviate from the assumption of purely exponential decay over distance.
Given that many observational studies assume exponential attenuation~\mbox{\citep[for examples see the review by][]{hermanFront.Mar.Sci.2024}}, we adopt the same framework to isolate and quantify the impact of the modelled reflections on apparent attenuation estimates.

Observational estimates of the apparent attenuation coefficient, $\alpha_a(\omega)$, are typically obtained by comparing wave spectra at two or more measurement locations.
When measurements are available at multiple locations, log-linear regression provides a simple and widely used method for estimating $\alpha_a$~\citep{squireNature1980,wadhamsJ.Geophys.Res.1988,stopaJGROceans2018,passerottiJ.Phys.Oceanogr.2022}.
More sophisticated approaches that incorporate physical models have also been proposed~\mbox{\citep{rogersJ.Geophys.Res.Oceans2016,chengJGROceans2017}}.
Here, we adopt the former empirical approach because it provides a model-independent estimate of apparent attenuation.

Since $S$ includes both wave energy reflected from the ice and propagating deeper into the cover, we calculate the apparent attenuation ($\alpha_a$) using only the forward-propagating component, converted to the surface-elevation spectrum, $S_\eta^{+}=W^2S^{+}$ (\S\ref{sec:elevation}), and normalised by the incident spectrum.
Thus, let $d$ be the distance from the ice edge and $S_\eta^{+}(d;\omega)$ the forward-propagating surface-elevation spectrum, with incident value $S_{\eta,\mathrm{inc}}(\omega)$ (the forward spectrum in the open-water cell next to the ice edge, where $S_\eta=S$).
The log-linear regression model, fitted separately at each frequency to the values at the centres of the ice-covered cells, $d_n = \left(n-\tfrac12\right)\Delta x$, is
\begin{equation}\label{eq:regression}
    \ln\!\left[\frac{S_\eta^{+}(d_n;\omega)}{S_{\eta,\mathrm{inc}}(\omega)}\right] = -\alpha_a(\omega)\,d_n + A_0(\omega),
\end{equation}
where %
$e^{A_0(\omega)}$ is the \textit{apparent transmission} across the ice edge, which provides an estimate for either $|\mathcal{T}_{\mathrm{w}\to\mathrm{ML}}|^2$ (broken ice) or $|\mathcal{T}_{\mathrm{w}\to\mathrm{EP}}|^2$ (consolidated ice) when the ice cover is uniform.
The apparent attenuation ($\alpha_a$) and apparent transmission ($e^{A_0}$) are fitted at each frequency and depend on the length $L$ of the fitted transect.
Values below $10^{-12}$ of the incident are excluded from the fits.
This calculation is performed over 150\,km of sea ice from the ice edge for each spectral component at steady state, after 24\,h of model simulation.

Fixing the intercept term, $A_0 = 0$, forces the fitted spectrum to equal the incident spectrum at the ice edge, and so assumes that no energy is lost at the edge itself, which does not hold if waves are reflected there.
This choice is implicit whenever attenuation is estimated relative to the incident open-water spectrum~\citep[e.g.,][]{hosekovaJGROceans2020, passerottiJ.Phys.Oceanogr.2022}.
We apply both fits, and denote the zero-intercept estimate by $\alpha_a^{(0)}$ to distinguish it from the free-intercept estimate $\alpha_a$.
If the surface-elevation spectrum drops across the edge by $|\mathcal{T}|^2$ and then decays exponentially, $S_\eta^{+}/S_{\eta,\mathrm{inc}} = |\mathcal{T}|^2e^{-\alpha d}$, the free-intercept fit recovers $A_0=\ln|\mathcal{T}|^2$ and $\alpha_a=\alpha$, whereas the least-squares fit through the origin gives
\begin{equation}\label{eq:zero_intercept_bias}
    \alpha_a^{(0)} = \alpha_a - A_0\,\ell = \alpha + \ln\!\left(\frac{1}{|\mathcal{T}|^2}\right)\ell,
    \qquad \ell = \frac{\sum_n d_n}{\sum_n d_n^2} \approx \frac{3}{2L},
\end{equation}
so the loss (reflection) at the edge is attributed to attenuation along the transect, and the bias decays as $1/L$.
The bias requires only a loss of energy at the edge followed by exponential decay, so it does not depend on the cause of the loss (reflection by the consolidated ice here, but also scattering at the edge or a change of ice type) or on the attenuation model.
The same applies to estimates referenced to the open-water spectrum at a single distance $d$ from the edge, for which the bias is $\ln(1/|\mathcal{T}|^2)/d$.

\begin{figure}[!htb]
    \centering
    \includegraphics[width=\linewidth]{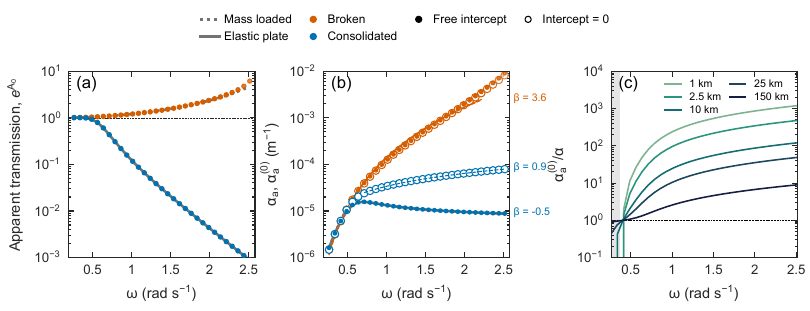}
    \caption{Transmission and apparent attenuation from log-linear regression (Eq.~\eqref{eq:regression}) of the forward surface-elevation spectrum, normalised by its incident value, in the steady broken (2\,m floes) and consolidated (500\,m floes) simulations of WIM-ML-EP.
    Filled markers: free intercept; open markers: intercept fixed at zero. Fainter markers are frequencies whose decay the grid does not resolve; they are excluded from the power laws.
    (a)~Apparent transmission across the ice edge, $e^{A_0}$, with the theoretical $|\mathcal{T}|^2$ of the mass-loaded (dotted) and elastic-plate (solid) regimes; the dashed line marks unit transmission.
    (b)~Apparent attenuation, $\alpha_a$ (filled) and $\alpha_a^{(0)}$ (open), with the theoretical attenuation of the two regimes (grey; dotted mass loaded, solid elastic plate) and power laws $\propto\omega^{\beta}$ fitted to each estimate (solid: free intercept; dashed: zero intercept), labelled with $\beta$.
    (c)~Ratio of the zero-intercept to the model attenuation, $\alpha_a^{(0)}/\alpha$, for consolidated ice fitted over the first 1, 2.5, 10, 25 and 150\,km (light to dark); the dashed line marks an unbiased estimate. In the shaded band $|\mathcal{T}|^2 \geq 1$ and the short-transect estimates are negative (not shown).
    }
    \label{fig:apparent_atten_and_transfer}
\end{figure}

Figure~\ref{fig:apparent_atten_and_transfer} compares the transmission and attenuation recovered by the regression of Eq.~\eqref{eq:regression} with the model values, for the broken and consolidated simulations of Table~\ref{tab:sims} (no breakup; $\Gamma = 5$\,Pa\,s\,m$^{-1}$), on a 100\,m grid over 150\,km of ice.
Panel~(a) shows the apparent transmission across the ice edge, $e^{A_0}$, panel~(b) the apparent attenuation with the exponent of a power law fitted to each estimate, and panel~(c) the dependence of the zero-intercept estimate on the length of the transect.
The theoretical solutions of the mass-loaded and elastic-plate regimes (Fig.~\ref{fig:dispersion-relations}) are drawn in grey for comparison.
Broken ice (2\,m floes) is mass loaded at every frequency, whereas consolidated ice (500\,m floes) is an elastic plate for $\omega \gtrsim 0.35$\,rad\,s$^{-1}$ and mass loaded at lower frequencies.

The regression with an intercept recovers the transmission across the ice edge (Fig.~\ref{fig:apparent_atten_and_transfer}a).
For consolidated ice, $e^{A_0}$ falls from near one at low frequency to 0.12 at $1$\,rad\,s$^{-1}$ ($T = 6.3$\,s) and $9\times10^{-4}$ at $2.5$\,rad\,s$^{-1}$ ($T = 2.5$\,s), and agrees with the theoretical $|\mathcal{T}|^2$ to within 0.9\,\%.
In broken ice, $e^{A_0}$ exceeds one, rising from 1.04 at $0.5$\,rad\,s$^{-1}$ to 2.4 at $2$\,rad\,s$^{-1}$: the surface elevation just inside mass-loaded ice is larger than in the incident waves (\S\ref{sec:transmission}, where $|\mathcal{T}|>1$ because $s_{\mathrm{w}\to\mathrm{ML}}<1$), and the fit agrees with theory to within 4\,\% where the decay is resolved ($\omega \leq 2.2$\,rad\,s$^{-1}$).
At higher frequencies, the 100\,m grid no longer resolves the decay of broken ice (fainter markers) and the fit departs from theory (6.2 against 4.7 at $2.5$\,rad\,s$^{-1}$).
The zero-intercept fit fixes $e^{A_0} = 1$ at every frequency, so it cannot detect any change at the edge.

The free-intercept attenuation $\alpha_a$ recovers the model attenuation to within 0.2\,\% for both covers over the resolved frequencies (Fig.~\ref{fig:apparent_atten_and_transfer}b), whereas the zero-intercept estimate $\alpha_a^{(0)}$ is wrong wherever the loss at the edge is large.
In broken ice, little energy is lost at the edge, and $\alpha_a^{(0)}$ is within 10\,\% of the model attenuation.
In consolidated ice, $\alpha_a^{(0)}$ exceeds the model attenuation by a factor of 1.1 at $0.5$\,rad\,s$^{-1}$ ($T = 12.6$\,s), 2.6 at $1$\,rad\,s$^{-1}$ ($T = 6.3$\,s) and 9 at $2.5$\,rad\,s$^{-1}$ ($T = 2.5$\,s), because the loss at the ice edge, which increases with frequency, is attributed to attenuation along the 150\,km transect.
Therefore, the zero-intercept estimate  increases with frequency, as a power law, whereas the model attenuation of consolidated ice decreases (exponents below).
The deviation is already a factor of two at the peak frequency of the incident spectrum ($\omega = 0.86$\,rad\,s$^{-1}$, $T \approx 7.3$\,s), so an attenuation estimated in this way would halve the predicted decay length of the waves that carry most of the energy.

The bias of the zero-intercept estimate depends strongly on the length of the transect (Fig.~\ref{fig:apparent_atten_and_transfer}c).
For consolidated ice at the peak frequency of the incident spectrum ($\omega = 0.86$\,rad\,s$^{-1}$, $T = 7.3$\,s), where 22\,\% of the elevation variance is transmitted across the ice edge, the zero-intercept attenuation exceeds the model attenuation by a factor of 158 for a 1\,km transect, 17 for 10\,km, 7 for 25\,km, 4 for 50\,km and 2 for 150\,km, so the bias remains large for separations of tens of kilometres.
Equation~\eqref{eq:zero_intercept_bias} reproduces these ratios to within 0.4\,\%.
The edge loss $\ln(1/|\mathcal{T}|^2)$ is negligible against the attenuation along the transect only when the transect is long compared with $\ln(1/|\mathcal{T}|^2)/\alpha$, which is the case for broken ice, where little is lost at the edge, but not for the short transects typical of buoy pairs in consolidated ice.
A pair of buoys inside a uniform cover is unaffected by the loss at the ice edge, but a pair at a distance $\Delta d$ apart that straddles the boundary between broken and consolidated ice measures $\alpha_\mathrm{pair} = \bar\alpha + \ln\!\left(1/|\mathcal{T}_{\mathrm{ML}\to\mathrm{EP}}|^2\right)/\Delta d$, where $\bar\alpha$ is the attenuation averaged along the pair, and so treats the loss at the boundary (Fig.~\ref{fig:ice_cover_over_time}b) as additional attenuation.

A power-law relationship, $\alpha(T) \propto T^{-\beta}$, is widely used to describe the dependence of attenuation on wave period~\citep[particularly in broken ice covers;][]{wadhamsJ.Geophys.Res.1975, meylanGeophys.Res.Lett.2014, montielJ.Phys.Oceanogr.2022}.
The power-law exponent, $\beta$, varies between observational studies but generally falls within the range of 2 to 4~\citep{meylanJ.Geophys.Res.Oceans2018, liuJ.Phys.Oceanogr.2020}.
This variability is suggested to depend on the physical properties of the ice cover~\citep{montielJ.Phys.Oceanogr.2022}.
Since $\omega \propto 1/T$, the relationship is equivalent to $\alpha \propto \omega^{\beta}$, the form fitted here.

We fit $\alpha_a \propto \omega^{\beta}$ by least squares on $\ln\alpha_a$ against $\ln\omega$ for both the free-intercept estimate, $\alpha_a$, and the zero-intercept estimate, $\alpha_a^{(0)}$ (Fig.~\ref{fig:apparent_atten_and_transfer}b, where the exponents are written beside the fits).
Only frequencies at which the grid resolves the decay are used ($\alpha\Delta x \leq 0.4$), which for broken ice is all frequencies up to 2.2\,rad\,s$^{-1}$ ($T \geq 2.8$\,s).
In broken ice, both estimates give $\beta = 3.6$, the exponent of the model attenuation itself, because little energy is lost at the edge and the intercept makes no difference.
In consolidated ice, the attenuation is not a power law over the whole frequency range: it peaks at $\omega = 0.71$\,rad\,s$^{-1}$ ($T = 8.8$\,s) and decreases at higher frequencies, i.e., it creates a rollover effect~\citep{wadhamsJ.Geophys.Res.1988}.
Therefore, we fit consolidated ice over $\omega \geq 0.7$\,rad\,s$^{-1}$ ($T \leq 9$\,s), where it is close to a power law.
The two estimates then differ in sign: the free-intercept fit gives $\beta = -0.5$, the exponent of the model attenuation, whereas the zero-intercept fit gives $\beta = 0.9$.
The exponents depend on the lower frequency bound of the fit by about $0.1$ ($-0.4$ to $-0.5$ and $0.9$ to $1.0$ for bounds between 0.5 and 1.6\,rad\,s$^{-1}$), which is a more realistic measure of their uncertainty than the 95\,\% confidence intervals of the regressions (below 0.15 in all cases), since the model output has no noise.

At longer periods ($T > 9$\,s), the attenuation of consolidated ice increases with frequency.
Over $\omega = 0.26$ to $0.7$\,rad\,s$^{-1}$ ($T = 9$ to 24\,s) the model attenuation has power-law $\beta \approx 2.6$ (between 2.2 and 2.9 depending on the window, as the cover is mass loaded at the longest periods, $\omega < 0.35$\,rad\,s$^{-1}$ where $\lambda_\mathrm{w} > 500$\,m, and an elastic plate above), which is of the order of the exponent of about three found in the analysis of Robinson--Palmer dissipation~\citep{meylanJ.Geophys.Res.Oceans2018}, implemented in WIM-ML-EP.

\FloatBarrier

\section{Conclusions and discussion}\label{sec:discussion}

We modified the WIM of \citet{williamsOceanModelling2013a} so that, as waves break the ice, its response changes from that of an elastic plate (consolidated ice, $\lambda_\mathrm{w} < \bar{D}$) to that of a mass-loaded surface (broken ice, $\lambda_\mathrm{w} > \bar{D}$), with reflection and transmission at each change of regime, in what we refer to as WIM-ML-EP.
We compared WIM-ML-EP with the original WIM in four sets of simulations.
Without breakup, we compared the propagation of waves into uniform broken and consolidated ice covers (\S\ref{sec:results_propagation}).
With breakup, we compared the evolution of an initially consolidated cover in WIM-ML-EP with that in the original WIM, at its fitted damping and at a damping tuned to give the same MIZ width, and with WIM-ML-EP without the energy loss at the consolidated edge (\S\ref{sec:results_breakup}).
We then tested the sensitivity of the MIZ width to the peak period, ice thickness and damping, using the strain balance of \citet{bennettsAnn.Glaciol.2015} to identify its causes (\S\ref{sec:miz_sensitivity}), and used the simulations as synthetic data to estimate the apparent attenuation (\S\ref{sec:apparent}).
For incident waves with $H_s = 1$\,m and $T_p = 7$\,s, the stronger attenuation in broken ice (about six times that in consolidated ice at the peak period) and the reflection at the edge of consolidated ice (15\,\% of the incident energy, integrated over the spectrum) narrowed the MIZ from 86 to 29\,km, despite the lower fitted damping of broken ice.
The energy lost at the ice edge also caused a log-linear fit from the edge, without an intercept, to overestimate the attenuation of consolidated ice, by factors of 158, 17 and 2 over transects of 1, 10 and 150\,km at the peak period.

Because both the stronger attenuation in broken ice and the transmission loss at the consolidated edge remove short-period energy, the MIZ width in WIM-ML-EP depends strongly on the peak period, whereas the damping parameter sets its magnitude (\S\ref{sec:miz_sensitivity}).
Relative to the original WIM, the MIZ width changed mainly through the stronger attenuation in broken ice, partly offset by the lower fitted damping, while the transmission loss at the boundary between broken and consolidated ice narrowed the MIZ by about a quarter (from 38 to 29\,km at $T_p = 7$\,s).
A single-regime model can be tuned to the same MIZ width, but only with a damping about three times its fitted value, which over-attenuates the waves that continue into the consolidated ice beyond the MIZ.
The dependence on ice thickness is opposite in the two models.
In the baseline simulation, thicker ice is broken over a longer distance, whereas in WIM-ML-EP it is broken over a shorter distance, consistent with the stronger attenuation in the broken part of the cover and the stronger reflections from thicker ice outweighing the larger strain.
\citet{kousalJGROceans2022} found a similar trend, although their model uses a different breakup criterion and reduces, rather than increases, the attenuation when the ice breaks (by a factor of 10 to 100).
In their model, thicker ice remained unbroken over a larger area because their attenuation model, which is proportional to the ice thickness, outweighed the increase in the breakup parameter.

The energy lost at an ice edge biases the attenuation estimated from the decay of the waves.
Observed power-law attenuation exponents typically vary from 2 to 4~\citep{meylanJ.Geophys.Res.Oceans2018, liuJ.Phys.Oceanogr.2020, rogersColdRegionsScienceandTechnology2021}.
They can change along a single transect as ice conditions change~\citep{stopaJGROceans2018}, with \citet{montielJ.Phys.Oceanogr.2022} finding $\beta \approx 3$ near the ice edge and in low-concentration areas, and $\beta \approx 1.5$ in consolidated, high-concentration ice.
In WIM-ML-EP, broken ice gives $\beta = 3.6$ with or without an intercept.
For consolidated ice, whose attenuation decreases with frequency ($\beta = -0.5$ for $T \leq 9$\,s), a regression without an intercept interprets reflections at the ice edge as dissipation, resulting in $\beta = 0.9$.
The bias decreases in inverse proportion to the length of the fitted transect, so it is larger over the short distances typically spanned by buoys than over the long transects simulated here, which may contribute to the wide spread of reported attenuation rates~\citep{collinsOceanDynamics2017, hermanFront.Mar.Sci.2024}.
The higher attenuation within 500\,m of the ice edge found by \citet{hosekovaJGROceans2020}, referenced to the incident open-water spectrum, has a similar form, although other processes at the edge not considered here, such as overwash~\citep{pittJGROceans2022}, may also contribute.
The edge loss may also contribute to the difference in attenuation between unbroken and broken ice reported in the field~\citep{collinsGeophys.Res.Lett.2015, ardhuinGeophysicalResearchLetters2020}.
\citet{collinsGeophys.Res.Lett.2015} measured waves from a ship at a single location, which does not distinguish dissipation within the ice from energy lost at the edge of the unbroken ice.
In WIM-ML-EP, dissipation is stronger in broken ice than in consolidated ice, yet the transmission loss at the consolidated edge can appear as strong attenuation in such a measurement.

We used Robinson--Palmer damping, which gives the frequency dependence of attenuation found in observations~\citep{meylanJ.Geophys.Res.Oceans2018}.
With it, broken ice attenuates waves more strongly than consolidated ice, but other damping models can behave differently.
Damping by anelastic flexure reduces the attenuation as the ice breaks~\citep{boutinJ.Geophys.Res.Oceans2018}, and a thickness-dependent damping~\citep{yuColdRegionsScienceandTechnology2022} may change how the MIZ width depends on ice thickness.
The bias in apparent attenuation, in contrast, requires only a loss of energy at the edge and does not depend on the dissipation model (\S\ref{sec:apparent}).
The ice cover considered is also simplified, as the modelled floe sizes change only through wave-induced breakup, in ice of uniform thickness.
Thermodynamics and drift change the floe sizes, thickness and types of ice across the sea ice covered ocean~\citep{batesonTheCryosphere2020, boutinTheCryosphere2021, massom2026}, and waves also promote small floes through pancake ice formation~\citep{dobleJ.Geophys.Res.2009, roachQuantifyingGrowthPancake2018, roachJ.Adv.Model.EarthSyst.2019}.
The model is also one-dimensional and neglects scattering, with waves normal to the ice edge, which is rarely the case in the Southern Ocean~\citep{fraserNatureCommunications2026}.
Therefore, the simulated MIZ widths are highly idealised, and are intended to isolate the effect of wave propagation on wave-induced breakup.

In conclusion, we have found that allowing the attenuation, transmission and reflection of waves to change as the ice breaks in a wave--ice interaction model strongly affects the extent of wave-induced breakup and the attenuation inferred from the decay of the waves.
It follows that predictions of MIZ widths from coupled wave--ice models will depend on how the change in wave propagation as the ice breaks is represented.
Moreover, our findings imply that attenuation rates estimated from observations near ice edges and referenced to the incoming wave field may, in part, arise from the energy lost at the edge.
This strengthens the call for concurrent
observations of the waves and the state of the ice cover.

\section*{Acknowledgements}
We thank Tim Williams for sharing the WIM model and Yawei Chen for helping to configure it.

\clearpage %
\appendix
\counterwithin{figure}{section}
\counterwithin{table}{section}
\renewcommand{\thefigure}{\thesection\arabic{figure}}
\renewcommand{\thetable}{\thesection\arabic{table}}

\section{Solution of the dispersion relation}
\label{app:dispersion_relation}

In water of depth $H$, the dispersion relation (Eq.~\eqref{eq:dispersion-relation}) without damping is
\begin{equation*}
    \left( \frac{F k_\mathrm{i}^4}{\rho_\mathrm{w}\omega^2} + \frac{g}{\omega^2} - \frac{\rho_\mathrm{i} h_\mathrm{i}}{\rho_\mathrm{w}} \right) k_\mathrm{i} \tanh(k_\mathrm{i} H) - 1 = 0,
\end{equation*}
which reduces to Eq.~\eqref{eq:dispersion-relation} with $\Gamma = 0$ in deep water.
Following \citet{williamsOceanModelling2013b}, the real root is found first, and the damping is then added as a perturbation, $k_\mathrm{i} \to k_\mathrm{i} + i\,\mathrm{Im}(k_\mathrm{i})$, giving the attenuation rate $\alpha = 2\,\mathrm{Im}(k_\mathrm{i})$ (\S\ref{sec:sol_disp_rel}).

For the elastic plate, the equation is nondimensionalised with the natural floe size, $\hat{D} = (F/\rho_\mathrm{w}\omega^2)^{1/5}$~\citep{squireColdRegionsScienceandTechnology2007}; writing $K_\mathrm{i} = k_\mathrm{i}\hat{D}$ gives
\begin{equation*}
    \left( K_\mathrm{i}^4 + \frac{g}{\omega^2 \hat{D}} - \frac{\rho_\mathrm{i} h_\mathrm{i}}{\rho_\mathrm{w} \hat{D}} \right) K_\mathrm{i} \tanh\left(\frac{K_\mathrm{i} H}{\hat{D}}\right) - 1 = 0,
\end{equation*}
whose root is found by Newton--Raphson iteration~\citep[see the appendices of][]{williamsOceanModelling2013b, liuJ.Phys.Oceanogr.2020}.
The solutions depend only on the ice properties and frequency, so they are computed once at initialisation.
For mass-loaded ice ($F = 0$) the same scaled equation is solved with the $K_\mathrm{i}^4$ term removed; $\hat{D}$, computed from the flexural rigidity of the ice, then serves only as a length scale.
Its root is again found by Newton--Raphson iteration, starting from the deep-water open-water wavenumber, $\omega^2/g$.
The damping is added to the mass-loaded root by the same perturbation as for the elastic plate.
The open-water wavenumber $k_\mathrm{w}$ is the root of the same equation with $F = h_\mathrm{i} = 0$.
In the WIM the depth is set to $H = 4\hat{D}$ (38--94\,m for $h_\mathrm{i} = 1$\,m over the modelled periods), which approximates deep water ($k_\mathrm{w}$ within 1\,\% of $\omega^2/g$) for $T \lesssim 10$\,s; at the longest periods the open-water wavenumber exceeds the deep-water value by 3\,\% ($T = 12$\,s) to 38\,\% ($T = 23.8$\,s).
Repeating the simulation of Fig.~\ref{fig:ice_cover_over_time} with $H = 20\hat{D}$ (190--470\,m) gives the same steady MIZ width (29\,km).

\section{Model parameters and grid convergence}\label{sec:parameters}

\begin{table}[!htb]
    \centering
    \caption[List of parameters used in WIM-ML-EP.]{List of parameters used in WIM-ML-EP and the original WIM. Most values are kept consistent with \cite{williamsOceanModelling2013a} to aid in comparisons.}
    \label{tab:parameters}
    \begin{tabular}{| l | p{6.3cm} | p{4.2cm} |}
        \hline
        \textbf{Symbol} & \textbf{Value/Unit} & \textbf{Description} \\
        \hline
        $a_{\mathrm{i}}$         & 1.0                & Areal ice concentration \\
        $\rho_{\mathrm{w}}$    & 1025\,kg\,m\(^{-3}\)    & Density of sea water \\
        $\rho_{\mathrm{i}}$    & 922.5\,kg\,m\(^{-3}\)     & Density of sea ice \\
        $g$    & 9.81\,m\,s$^{-2}$     & Gravitational acceleration \\
        $Y$         & 5.49\,GPa          & Effective Young's modulus. \\
        $\nu$         & 0.3          & Poisson's ratio \\
        $\mathcal{C}$ & 0.7 & Courant number \\
        $\Delta t$  & $=\mathcal{C}\,\Delta x / \max(c_{g,\mathrm{eff}})$ ($\approx 38$\,s at $\Delta x = 1$\,km)          & Time step \\
        $\Delta x$ & 100\,m (Figs.~\ref{fig:illustrative_example}, \ref{fig:apparent_atten_and_transfer}), 1\,km (Fig.~\ref{fig:ice_cover_over_time}), 2\,km (Fig.~\ref{fig:miz_width_senstivity}) & Grid spacing\\
        $N_x$ & 420 (Fig.~\ref{fig:illustrative_example}), 800 (Fig.~\ref{fig:ice_cover_over_time}), 525 (Fig.~\ref{fig:miz_width_senstivity}), 1550 (Fig.~\ref{fig:apparent_atten_and_transfer}) & Number of grid cells\\
        $D_{\min}$ & 2\,m & Minimum floe size \\
        $D_\mathrm{init}$ & 500\,m & Initial maximum floe diameter \\
        $T_{\min}$ & 2.5\,s & Minimum wave period\\
        $T_{\max}$ & 23.8\,s & Maximum wave period \\
        $\Delta \omega$ & 7.5$\times10^{-2}$\,rad\,s$^{-1}$ & Spectral resolution\\
        $H_{s}$ & 1\,m & Incident significant wave height\\
        $T_{p}$ & 7\,s (4--12\,s in Fig.~\ref{fig:miz_width_senstivity}a) & Incident peak period\\
        $h_{\mathrm{i}}$ & 1\,m (0.3--1.7\,m in Fig.~\ref{fig:miz_width_senstivity}b) & Ice thickness\\
        $c_{g,\mathrm{eff}}$& $=\sqrt{\frac{g\lambda_\mathrm{w}}{8\pi}}$ m\,s$^{-1}$ & Effective group velocity\\
        $t_{\max}$ & 12\,h (Fig.~\ref{fig:illustrative_example}), 24\,h (Fig.~\ref{fig:apparent_atten_and_transfer}), 48\,h (Figs.~\ref{fig:ice_cover_over_time}, \ref{fig:miz_width_senstivity}; 96\,h for the longest-wave WIM-ML-EP runs of Fig.~\ref{fig:miz_width_senstivity}) & Simulation duration \\
        $X_1$ & 5\,km (Figs.~\ref{fig:illustrative_example}, \ref{fig:apparent_atten_and_transfer}), 50\,km (Figs.~\ref{fig:ice_cover_over_time}, \ref{fig:miz_width_senstivity}) & Ice edge location\\
        $\varepsilon_c$ & 4.99$\times10^{-5}$ ($=\sigma_c/Y$, $\sigma_c \approx 0.27$\,MPa) & Critical strain \\
        $\mathbb{P}_c$ & $e^{-1}$ & Critical breakup probability \\
        $\gamma$ & 1.85 & Exponent of the floe size distribution \\
        $H$ & $4\hat{D}$ (38--94\,m for $h_\mathrm{i} = 1$\,m) & Water depth in the dispersion relation \\
        $\Gamma$ & 5.0\,Pa\,s\,m$^{-1}$ (fitted: 5 ML, 13 EP; original WIM 13, or 38 tuned to the WIM-ML-EP MIZ width) &  Damping parameter\\

        \hline
    \end{tabular}
\end{table}

The convergence of the results with grid spacing is summarised in Table~\ref{tab:grid}.
The time step is set by the Courant--Friedrichs--Lewy condition, so it is refined with the grid spacing; refining the grid tests $\Delta x$ and $\Delta t$ together.
For the breakup simulation of Fig.~\ref{fig:ice_cover_over_time} (WIM-ML-EP, $H_s = 1$\,m, $T_p = 7$\,s), the steady MIZ width is 28.7--30\,km on grids from 100\,m to 2\,km and the time to reach 90\,\% of it is 1.6--1.7\,h, and the steady forward wave height on the 500\,m and 1\,km grids differs from that on the 100\,m grid by at most 0.005 of the incident value (beyond 5\,km of the ice edge and away from the front, where the front position differs by a fraction of a coarse cell).
The MIZ widths of the sweeps of Fig.~\ref{fig:miz_width_senstivity}, computed on the 2\,km grid, agree with those on the finer grids to within 1\,km for $T_p \ge 5$\,s.
At $T_p = 4$\,s the MIZ is a single cell wide on every grid, so that width is not resolved and the value plotted is an upper bound.
The apparent attenuation of Fig.~\ref{fig:apparent_atten_and_transfer} requires the decay of each spectral component to be resolved within a cell: on the 1\,km grid the attenuation in broken ice agrees with that on the 100\,m grid to within 2\,\% for $\omega \le 1.3$\,rad\,s$^{-1}$ ($T \ge 4.8$\,s), where $\alpha\Delta x \le 0.4$, but not at higher frequencies, so those simulations use the 100\,m grid.

\begin{table}[!htb]
    \centering
    \caption{Grid convergence of the breakup simulations. $\Delta t$ is the CFL time step ($\mathcal{C} = 0.7$). Breakup run: steady MIZ width $d_\mathrm{MIZ}$ and time to reach 90\,\% of it, $t_{90}$. Sweeps: WIM-ML-EP MIZ widths of Fig.~\ref{fig:miz_width_senstivity}a ($H_s = 1$\,m, $h_\mathrm{i} = 1$\,m). Dashes: not run.}
    \label{tab:grid}
    \small\setlength{\tabcolsep}{4pt}
    \begin{tabular}{r r c c c c c c}
        \hline
        & & \multicolumn{2}{c}{Breakup run ($T_p = 7$\,s)} & \multicolumn{4}{c}{Sweep MIZ width [km] at $T_p$} \\
        $\Delta x$ & $\Delta t$ [s] & $d_\mathrm{MIZ}$ [km] & $t_{90}$ [h] & 5\,s & 6\,s & 10\,s & 12\,s \\
        \hline
        2\,km   & 75  & 30   & --   & 6 & 16 & 74 & 94 \\
        1\,km   & 38  & 29.0 & 1.66 & 5 & 15 & 75 & 94 \\
        500\,m  & 19  & 29.0 & 1.67 & 5 & 15 & -- & -- \\
        100\,m  & 3.8 & 28.7 & 1.63 & -- & -- & -- & -- \\
        \hline
    \end{tabular}
\end{table}

\section{Damping parameter fitted to observations}\label{app:damping_fit}

\begin{figure}[!htb]
    \centering
    \includegraphics[width=\linewidth]{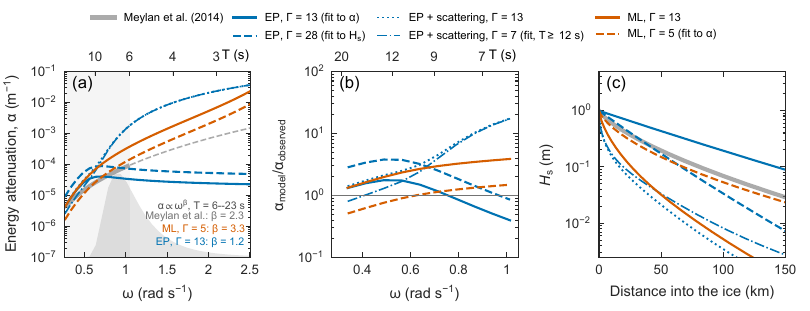}
    \caption{Damping parameter fitted to the attenuation observed by \citet{meylanGeophys.Res.Lett.2014}.
    (a) Energy attenuation against angular frequency for ice 1\,m thick: the observations (thick grey over 6--23\,s, dashed where extrapolated); EP and ML with $\Gamma = 13$\,Pa\,s\,m$^{-1}$ (solid); EP with $\Gamma = 28$ and ML with $\Gamma = 5$\,Pa\,s\,m$^{-1}$ (dashed); and EP with the scattering of the WIM for elastic floes of mean length 100\,m added, with $\Gamma = 13$ (dotted) and $\Gamma = 7$\,Pa\,s\,m$^{-1}$ (dash-dotted). The incident spectrum ($H_s = 1$\,m, $T_p = 7$\,s) is shaded, and the text gives the exponent $\beta$ of a power law fitted over the observed periods.
    (b) Model attenuation divided by the observed.
    (c) Significant wave height of the incident spectrum against distance into the ice, from attenuation alone.
    The top axes of (a) and (b) give the wave period, $T = 2\pi/\omega$.}
    \label{fig:equivalent_damping}
\end{figure}

We fit $\Gamma$ in each regime to the attenuation measured in the broken ice of the Antarctic MIZ by \citet{meylanGeophys.Res.Lett.2014}, $\alpha(T) = a/T^2 + b/T^4$ with $a = 2.12\times10^{-3}$\,s$^2$\,m$^{-1}$ and $b = 4.59\times10^{-2}$\,s$^4$\,m$^{-1}$ (energy attenuation, fitted to median values at periods of 6--23\,s).
A least-squares fit of $\ln\alpha$ over the observed periods gives $\Gamma = 5$\,Pa\,s\,m$^{-1}$ for ML and $\Gamma = 13$\,Pa\,s\,m$^{-1}$ for EP, the value of the original WIM (Fig.~\ref{fig:equivalent_damping}a).
Over these periods the model attenuation is 0.5--1.5 times the observed for ML with $\Gamma = 5$ and 0.4--1.8 times for EP with $\Gamma = 13$, against 1.3--3.9 times for ML with $\Gamma = 13$ (Fig.~\ref{fig:equivalent_damping}b).
The two regimes differ in their frequency dependence: a power law fitted over the observed periods has $\beta = 3.3$ for ML and $1.2$ for EP, against $2.3$ for the observations.

Fitting the EP instead to the significant wave height along the transect, computed from attenuation alone (Fig.~\ref{fig:equivalent_damping}c), requires $\Gamma \approx 28$\,Pa\,s\,m$^{-1}$, which over-attenuates long waves by a factor of up to about 4 (Fig.~\ref{fig:equivalent_damping}b).
Because the EP attenuation varies little with frequency, this value depends strongly on the peak period ($\Gamma \approx 12$ for $T_p = 10$\,s and $\approx 9$ for $T_p = 12$\,s), whereas the ML value varies only between about 4 and 6.

Adding the scattering of the WIM for elastic floes of mean length 100\,m, as in \citet{massomNature2018}, overestimates the attenuation of short waves by more than an order of magnitude (up to 17 times), whatever the value of $\Gamma$: both with $\Gamma = 13$, the configuration of \citet{williamsOceanModelling2013b}, and with $\Gamma = 7$, fitted to the observations at periods of 12\,s and longer, the approach of \citet{massomNature2018}, who obtained $\Gamma = 13.5$\,Pa\,s\,m$^{-1}$.
The observations were made mostly among floes 2--20\,m across, for which the scattering attenuation would be 5--50 times larger, and the long-floe approximation~\citep{bennettsProc.R.Soc.A.2012} does not apply to floes much shorter than the wavelength.

The observations were made at ice concentrations of 21--58\,\%~\citep{meylanGeophys.Res.Lett.2014}, whereas the model has full concentration, so the fitted values are effective values for a full ice cover.
They change little at 0.75\,m, the middle of the 0.5--1\,m thickness estimated during the observations~\citep{kohoutNature2014}: $\Gamma \approx 5$ for ML and $\approx 10$\,Pa\,s\,m$^{-1}$ for EP.

\section{Implementation of transmission at interfaces}\label{app:amp_drop_implementation}

The energy balance (Eq.~\eqref{eq:wave_energy_balance}) is advected with the third-order weighted essentially non-oscillatory (WENO) scheme of the WIM code, with a positivity-preserving flux limiter and second-order Runge--Kutta time stepping.
Cell $i$ holds the cell-mean energy $S_i$ and exchanges energy with its neighbours through the fluxes $\Phi_{i\pm1/2}$ at its faces, so that for waves travelling in $+x$
\begin{equation*}
    \frac{\mathrm{d}S_i}{\mathrm{d}t} = -\frac{\Phi_{i+1/2}-\Phi_{i-1/2}}{\Delta x}.
\end{equation*}

Transmission is a property of the interface between two regimes, so it is applied to the energy flux through the face between them rather than to the energy in a cell.
For each frequency, a transmitted fraction $\tau_{i-1/2}$ is assigned to every face: the transmitted energy fraction $1-|\mathcal{R}|^2$ of \S\ref{sec:transmission} at the ice edge and at the boundary between broken and consolidated ice, and 1 elsewhere.
After the limited flux $\Phi_{i-1/2}$ has been computed, the upstream cell loses the full flux, the downstream cell gains $\tau_{i-1/2}\Phi_{i-1/2}$, and the remainder, $(1-\tau_{i-1/2})\Phi_{i-1/2}$, is added to the energy travelling in $-x$ in the upstream cell.
The modification is applied in both stages of the Runge--Kutta step, with the reflected energy weighted in the same way, so the total energy is conserved.
The fractions are recomputed every time step, so the boundary between broken and consolidated ice follows the breakup front.

Applying the transmission to the flux reduces each spectral component once, by exactly $\tau$, independently of the grid spacing, time step and group velocity.
Multiplying the energy of the first ice cell by $\tau$ at every time step would instead reduce energy that is already in the cell: for donor-cell advection with Courant number $\mathcal{C} = c_g\Delta t/\Delta x$, the transmission realised in this way is $\tau\mathcal{C}/[1-\tau(1-\mathcal{C})]$, which is much smaller than $\tau$ for the slow, short waves with small $\mathcal{C}$ (0.21 instead of 0.73 for $\mathcal{C} = 0.1$).
In a test with constant group velocity, the flux-based method transmitted a fraction $\tau$ of the energy for all Courant numbers between 0.05 and 0.7.
As in the WIM, energy is advected at the open-water group velocity in every regime ($c_{g,\mathrm{eff}}$, Table~\ref{tab:parameters}), so $S$ is proportional to the energy flux, and the transmitted energy flux and $S$ are reduced by the same factor.
This approximation does not affect the surface elevation, which is recovered from the energy flux through the admittance (\S\ref{sec:elevation}), nor any steady state, because $\alpha$ is an attenuation per unit distance and Eq.~\eqref{eq:wave_energy_balance} at steady state does not contain $c_g$; it affects only the speed at which waves, and hence the breakup front, advance.

\section{Comparison with \texorpdfstring{\citet{pittProc.R.Soc.A.2024}}{Pitt and Bennetts (2024)}}\label{app:pitt}

\begin{figure}[!htb]
    \centering
    \includegraphics[width=\linewidth]{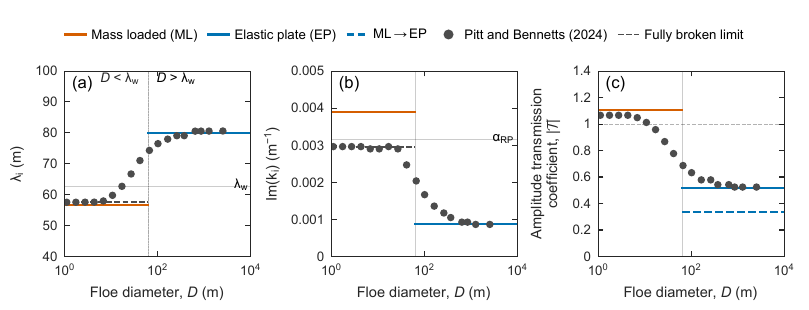}
    \caption{Transition from open water to the mass-loaded (orange, $D < \lambda_\mathrm{w}$) or elastic-plate (blue, $D > \lambda_\mathrm{w}$) regime as a function of floe diameter, $D$, for $\omega = 1$\,rad\,s$^{-1}$ ($\lambda_\mathrm{w} \approx 63$\,m), with the parameters of \citet{pittProc.R.Soc.A.2024}.
    (a) Wavelength in ice, $\lambda_\mathrm{i}$; (b) amplitude attenuation coefficient, $\mathrm{Im}(k_\mathrm{i})$ (half the energy attenuation rate $\alpha$); (c) amplitude transmission coefficient at the ice edge, $|\mathcal{T}|$ (the surface-elevation amplitude relative to the incident amplitude), with the transmission from mass-loaded to elastic-plate ice dashed.
    Vertical grey line: $D = \lambda_\mathrm{w}$; horizontal grey line in (a): $\lambda_\mathrm{w}$.
    Grey dots are from the floe-size-dependent model of \citet{pittProc.R.Soc.A.2024} (in (c), their transferred amplitude), and grey dashed lines their fully broken limit; the solid grey line in (b) is the Robinson--Palmer attenuation without ice mass.}
    \label{fig:amp_drop_transmission}
\end{figure}

We compare the two regimes with the floe-size-dependent model of \citet{pittProc.R.Soc.A.2024}, using their nondimensional flexural rigidity ($10^4$), ice mass (1) and damping (0.1) with $g = 10$\,m\,s$^{-2}$, which correspond to $h_\mathrm{i} = 1.11$\,m, $Y = 0.82$\,GPa and $\Gamma = 324$\,Pa\,s\,m$^{-1}$ (Fig.~\ref{fig:amp_drop_transmission}).
The elastic-plate edge transmission is $(k_\mathrm{EP}/k_\mathrm{w})|\tilde{\mathcal{T}}|$, with $\tilde{\mathcal{T}}$ from the edge solution for their plate (no draught or damping), which agrees with theirs.
Their transferred amplitude, their name for $|\mathcal{T}|$, is the surface-elevation amplitude extrapolated to the ice edge from a fit to the wave field in the ice.

The wavelength and attenuation change discontinuously at $D = \lambda_\mathrm{w}$, where the regime changes.
For large floes, the elastic-plate values agree with those of \citet{pittProc.R.Soc.A.2024} to within about 1\,\%, the residual arising from the finite depth in our solver.
For small floes, their fully broken limit (Bloch waves in a cover of touching floes) has a wavelength close to that of the mass-loaded regime (57.5 against 56.5\,m; open water 62.8\,m) but a lower attenuation, so the mass-loaded regime overestimates the attenuation at a given $\Gamma$, by a factor of 1.3 at this frequency and 4.7 at $\omega = 2$\,rad\,s$^{-1}$.
Their transition between the two limits is gradual, over $D \approx 5$--300\,m, whereas ours is a step at $D = \lambda_\mathrm{w}$.

At this frequency, the attenuation in the mass-loaded regime is about 4.4 times that in the elastic plate.
Almost all (99.7\,\%) of the incident energy is transmitted from open water into broken ice, 95\,\% into the elastic plate, but only about 50\,\% from broken to consolidated ice.
The reflection at the edge of the elastic plate increases strongly with frequency (Fig.~\ref{fig:dispersion-relations}c).

\section{Surface elevation in the two models}\label{app:elevation}

In WIM-ML-EP, $W^2 = 1/s_{\mathrm{w}\to j}$ in regime $j\in\{\mathrm{w},\mathrm{ML},\mathrm{EP}\}$, where $s_{\mathrm{w}\to j}$ is the admittance from open water to that regime (\S\ref{sec:transmission}; $s_{\mathrm{w}\to\mathrm{w}}=1$).
For a consolidated cover, \cite{williamsOceanModelling2013a} use $W = k_\mathrm{i}|\tilde{\mathcal{T}}|/k_\mathrm{w}$, where $\tilde{\mathcal{T}}$ is the transmission coefficient of \cite{williamsJournalofFluidsandStructures2009}; this is $|\mathcal{T}_{\mathrm{w}\to\mathrm{EP}}|$ in the notation of \S\ref{sec:transmission}.
Since a wave crossing an interface from medium $i$ to medium $j$ has $S$ multiplied by $s_{i\to j}|\mathcal{T}_{i\to j}|^2$, with $s_{i\to j} = s_{\mathrm{w}\to j}/s_{\mathrm{w}\to i}$ (\S\ref{sec:transmission}), Eq.~\eqref{eq:S_eta} gives
\begin{equation*}
    S_{\eta,j} = |\mathcal{T}_{i\to j}|^2\,S_{\eta,i},
\end{equation*}
for every interface, including ML to EP.
At the edge of a consolidated cover,
\begin{align*}
    \text{original WIM:}\quad & S = S_\mathrm{w}, \quad W^2 = |\mathcal{T}_{\mathrm{w}\to\mathrm{EP}}|^2
    && \Rightarrow\quad S_\eta = |\mathcal{T}_{\mathrm{w}\to\mathrm{EP}}|^2 S_\mathrm{w},\\
    \text{WIM-ML-EP:}\quad & S = s_{\mathrm{w}\to\mathrm{EP}}|\mathcal{T}_{\mathrm{w}\to\mathrm{EP}}|^2 S_\mathrm{w}, \quad W^2 = 1/s_{\mathrm{w}\to\mathrm{EP}}
    && \Rightarrow\quad S_\eta = |\mathcal{T}_{\mathrm{w}\to\mathrm{EP}}|^2 S_\mathrm{w},
\end{align*}
that is, the factor $s_{\mathrm{w}\to\mathrm{EP}}|\mathcal{T}_{\mathrm{w}\to\mathrm{EP}}|^2$ removed from $S$ at the edge in WIM-ML-EP is restored by $W^2$.
With the same damping, the two spectra then decay identically through a uniform cover.

\FloatBarrier
\bibliographystyle{plainnat}
\bibliography{references}

\end{document}

%% file: figures/schematic-3panel.tex


\begin{tikzpicture}

\def\panelwidth{8.2}    
\def\panelheight{1.25}   
\def\panelspacing{2.5}  

\def\floeTop{\panelheight + 0.05}                  
\def\floeBottom{\panelheight - 0.9*(\panelheight)} 
\newcommand{\rtarrows}[3]{%
  \draw[densely dotted] (#1,\panelheight-0.6) -- (#1,\panelheight+0.8);
  \draw[->,thick] (#1,\panelheight+0.8) -- ++(-0.45,0) node[left] {\footnotesize #2};
  \draw[->,thick] (#1,\panelheight+0.8) -- ++(0.45,0) node[right] {\footnotesize #3};}
\node[below, align=center] at (-0.75,\panelheight+1.0) {\parbox{3cm}{\centering (a)}};

\draw[->,thick] (0,0) -- (\panelwidth,0) node[right] {\small Seabed};

\draw[thick,domain=0:\panelwidth,samples=100,smooth] plot (\x, {0.25*cos(180*\x) + \panelheight});
\node[below, align=center] at (2,0.7) {\parbox{3cm}{\centering Open water}};

\draw[fill=cyan!50!gray!20] (3.5,\panelheight-0.5) rectangle (\panelwidth,\panelheight+0.55);
\node[below, align=center] at (\panelwidth-2.5,0.7) {\parbox{3cm}{\centering Consolidated ice}};

\draw[<->] (3.5,\panelheight+0.55) -- (\panelwidth,\panelheight+0.55) node[pos=0.72,above] {\small $D_{\max}$};
\draw[-,thick] (0,\panelheight+0.5) -- (0,0) node[midway,left] {};

\draw[thick,->] (0,0) -- (0,\panelheight+0.5);
\draw[->,thick] (0.2,\panelheight+0.5) -- (1.3,\panelheight+0.5) node[midway,above] {\footnotesize Incident waves};

\rtarrows{3.5}{$\mathcal{R}_{\mathrm{w,EP}}$}{$\mathcal{T}_{\text{w},\text{EP}}$}

\draw[thick,->] (0,0) -- (0.5,0) node[below] {\small $x$};
\draw[thick,->] (0,0) -- (0,\panelheight+0.5) node[left] {\small $z$};
\draw[-|,thick] (-0.0,0) -- (-0.0,\panelheight) node[midway, left, yshift=6.5mm, xshift=0mm] {\tiny $0$};
\draw[-|,thick] (-0.0,0.01) -- (-0.0,0.01) node[midway, left] {\tiny $-H$};

\begin{scope}[yshift=-\panelspacing cm]

\node[below, align=center] at (-0.75,\panelheight+1.0) {\parbox{3cm}{\centering (b)}};

\draw[thick, ->] (0,0) -- (\panelwidth,0) node[right] {};

\draw[thick,domain=0:\panelwidth-1,samples=100,smooth] plot (\x, {0.25*cos(180*\x) + \panelheight});



\def\waveAmp{0.1}
\def\waveBase{\panelheight}
\pgfmathsetmacro{\ywave}{\waveAmp*cos(180*3.5) + \waveBase}
\pgfmathsetmacro{\ywave}{\waveAmp*cos(180*3.5) + \waveBase}
\draw[fill=cyan!20] (3.5, \ywave - 0.5) rectangle (4.6, \ywave+0.55);
\pgfmathsetmacro{\ywave}{\waveAmp*cos(180*4.7) + \waveBase}
\draw[fill=cyan!20] (4.7, \ywave - 0.5) rectangle (5.8, \ywave+0.55);

\pgfmathsetmacro{\ywave}{\waveAmp*cos(180*5.8) + \waveBase}
\draw[fill=cyan!20] (5.9, \ywave - 0.5) rectangle (7.0, \ywave+0.55);

\pgfmathsetmacro{\ywave}{\waveAmp*cos(180*6.9) + \waveBase}
\draw[fill=cyan!20] (7.1, \ywave - 0.5) rectangle (8.2, \ywave+0.55);

\node[below, align=center] at (\panelwidth-2.5,0.7) {\parbox{5cm}{\centering Broken ice ($F=0$)}};

\pgfmathsetmacro{\ywave}{\waveAmp*cos(180*5.8) + \waveBase}
\draw[<->] (5.9,\ywave+0.55) -- (7.0,\ywave+0.55) node[midway,above] {\small $D$};

\draw[<-,thick] (0,\panelheight+0.5) -- (0,0) node[midway,left] {};

\rtarrows{3.5}{$\mathcal{R}_{\mathrm{w,ML}}$}{$\mathcal{T}_{\text{w},\text{ML}}$}

\draw[<->] (1, \panelheight-0.25) -- (3, \panelheight-0.25) node[midway, below] {\small $\lambda_{\text{w}}$};

\end{scope}

\begin{scope}[yshift=-2*\panelspacing cm]

\node[below, align=center] at (-0.75,\panelheight+1.0) {\parbox{3cm}{\centering (c)}};

\draw[thick, ->] (0,0) -- (\panelwidth,0) node[right] {};

\draw[thick,domain=0:\panelwidth-1,samples=100,smooth] plot (\x, {0.25*cos(180*\x) + \panelheight});

\def\waveAmp{0.1}
\def\waveBase{\panelheight}
\pgfmathsetmacro{\ywave}{\waveAmp*cos(180*0.75) + \waveBase}
\draw[fill=cyan!20] (0.0, \ywave - 0.5) rectangle (1.0, \ywave+0.55);
\pgfmathsetmacro{\ywave}{\waveAmp*cos(180*1.75) + \waveBase}
\draw[fill=cyan!20] (1.1, \ywave - 0.5) rectangle (2.2, \ywave+0.55);
\pgfmathsetmacro{\ywave}{\waveAmp*cos(180*2.9) + \waveBase}
\draw[fill=cyan!20] (2.3, \ywave - 0.5) rectangle (3.4, \ywave+0.55);


\node[below, align=center] at (2,0.7) {\parbox{3cm}{\centering Broken ice}};

\draw[fill=cyan!50!gray!20] (3.5,\panelheight-0.5) rectangle (\panelwidth,\panelheight+0.55);
\node[below, align=center] at (\panelwidth-2.5,0.7) {\parbox{3cm}{\centering Consolidated ice}};

\draw[<-,thick] (0,\panelheight+0.5) -- (0,0) node[midway,left] {};

\rtarrows{3.5}{$\mathcal{R}_{\mathrm{ML,EP}}$}{$\mathcal{T}_{\text{ML},\text{EP}}$}

\end{scope}

\end{tikzpicture}


%% file: figures/flow_chart_v2.tex

\begin{tikzpicture}[
    font=\small,
    >={Stealth[length=2.2mm]},
    box/.style={draw=black!60, rounded corners=2pt, fill=white, align=center,
                text width=3.6cm, minimum height=1.0cm, inner sep=3pt},
    io/.style={box, fill=black!8, text width=2.3cm},
    new/.style={box, draw=orange!80!black, fill=orange!12, line width=0.9pt},
    arrow/.style={->, thick, black!70, shorten >=1pt, shorten <=1pt},
    loop/.style={->, thick, black!45, rounded corners=6pt},
]
\pgfdeclarelayer{v2background}
\pgfsetlayers{v2background,main}
\def\new#1{\textcolor{orange!75!black}{#1}}

\node[io] (in) at (0, 0.6) {\textbf{Input}\\[1pt] $S(\omega)$, $D_{\max}$, $h_\mathrm{i}$};

\node[box, text width=3.3cm] (init) at (3.7, 0.6) {\textbf{Initialisation}\\[1pt]
    Solve for\\
    $\alpha_\mathrm{EP}$\new{, $\alpha_\mathrm{ML}$}\\
    $|\mathcal{T}|_{\mathrm{w}\to\mathrm{EP}}$\\
    \new{$|\mathcal{T}|_{\mathrm{w}\to\mathrm{ML}}$, $|\mathcal{T}|_{\mathrm{ML}\to\mathrm{EP}}$}};

\node[new] (regime) at (8.4, 3.3) {\textbf{Regime} (each $\omega$)\\[1pt]
    ML if $\lambda_\mathrm{w} > \bar{D}$, else EP\\
    {\footnotesize $\bar{D}$: mean floe size}};
\node[box, below=0.45cm of regime] (adv) {\textbf{Advect waves}\\[1pt]
    \new{flux $\times\,s|\mathcal{T}|^2$ at the ice edge and at the first ML--EP interface; remainder reflected}};
\node[box, below=0.45cm of adv] (att) {\textbf{Attenuate waves}\\[1pt]
    ($\alpha_\mathrm{EP}$\new{\ or $\alpha_\mathrm{ML}$})};
\node[box, below=0.45cm of att] (brk) {\textbf{Break up ice}\\[1pt]
    strain from $S_\eta = W^2 S$;\\
    updates $D_{\max}$ ($\geq D_{\min}$)};

\node[io] (out) at (13.2, 0.6) {\textbf{Output}\\[1pt] $S(\omega)$, $D_{\max}$};

\coordinate (loopx) at ($(brk.east) + (0.85, 0)$);   
\begin{pgfonlayer}{v2background}
    \node[draw=black!50, rounded corners=4pt, fill=black!3, inner sep=0.35cm,
          fit=(regime)(adv)(att)(brk)(loopx)] (core) {};
\end{pgfonlayer}
\node[anchor=south, font=\small\bfseries, black!70] at (core.north) {Each time step, for each $\omega$};

\draw[arrow] (in) -- (init);
\draw[arrow] (init) -- (core.west |- init);
\draw[arrow] (regime) -- (adv);
\draw[arrow] (adv) -- (att);
\draw[arrow] (att) -- (brk);
\draw[loop] (brk.east) -- (loopx) |- (regime.east)
    node[pos=0.3, sloped, above, font=\footnotesize, black!60] {next time step};
\draw[arrow] (core.east |- out) -- (out);

\node[box, text width=3.3cm, minimum height=0.5cm, font=\footnotesize, anchor=west]
    (k1) at ($(in.west |- brk) + (0, 0.3)$) {Original WIM};
\node[new, text width=3.3cm, minimum height=0.5cm, font=\footnotesize, below=0.15cm of k1]
    {Added in WIM-ML-EP};
\end{tikzpicture}